\documentclass[sigconf,screen]{acmart}
\usepackage{csquotes}
\usepackage{multirow}

\newif\ifrevision
\revisionfalse

\ifrevision
    \newcommand{\RR}[1]{\textcolor{blue}{#1}}
    \newcommand{\old}[1]{\textcolor{gray}{#1}}
\else
    \newcommand{\RR}[1]{#1}
    \newcommand{\old}[1]{}
\fi

\usepackage{tikz} 
\usetikzlibrary{positioning, calc}
\usepackage{booktabs}
\usepackage{tabularx}
\usepackage{array}
\AtBeginDocument{%
  }

\copyrightyear{2027}
\acmYear{2027}
\setcopyright{cc}
\setcctype{by}
\acmConference[CHI '27]{Proceedings of the 2027 CHI Conference on Human Factors in Computing Systems}{May 10--14, 2027}{Pittsburgh, PA, USA}
\acmBooktitle{Proceedings of the 2027 CHI Conference on Human Factors in Computing Systems (CHI '27), May 10--14, 2027, Pittsburgh, PA, USA}
\acmDOI{10.1145/3856830.3875986}
\acmISBN{979-8-4007-3071-9/2027/05}

\newcommand{\name}{\texorpdfstring{\mbox{\textit{aCADemy}}}{aCADemy}}
\begin{document}

\title{\name: Guided Reflection on Fabrication-centric CAD Decisions Through AI}
\author{Shuo Feng}
\affiliation{%
  \institution{Cornell Tech}
 \city{New York}
\country{USA}
}
\email{sf522@cornell.edu}
\orcid{0000-0003-2350-321X}

\author{Wenqing Pan}
\affiliation{%
  \institution{Cornell Tech}
 \city{New York}
\country{USA}}
\email{wp273@cornell.edu}

\author{Yixuan Gao}
\affiliation{%
  \institution{Cornell Tech}
 \city{New York}
\country{USA}}
\email{yg478@cornell.edu}
\orcid{0000-0003-1778-3104}

  \author{Ritik Batra}
\affiliation{%
  \institution{Cornell Tech}
 \city{New York}
\country{USA}
  }
  \email{rb887@cornell.edu}
  \orcid{0000-0002-4476-5107}

\author{Rene F. Kizilcec}
\affiliation{%
  \institution{Cornell University}
  \city{Ithaca}
  \country{USA}}
\email{kizilcec@cornell.edu}
\orcid{0000-0001-6283-5546}

\author{Thijs Roumen}
\affiliation{%
  \institution{Cornell Tech}
  \city{New York}
  \country{USA}}
\email{thijs.roumen@cornell.edu}
\orcid{0000-0003-2042-6597}
\renewcommand{\shortauthors}{Feng et al.}

\begin{abstract}

When designing in Computer-Aided Design (CAD) for fabrication, modifications users make to a model form decisions (e.g., dimension change, reinforcing weaknesses, fabrication method) leading to a fabricated object. Cutting-edge AI tools automate these decisions, making it easier for non-experts to design and fabricate. Simultaneously, this reduces opportunities for users to reflect on design decisions and understand the reasoning behind design choices.

We propose \name{}, an AI-based CAD interface that supports users in making informed design decisions. \name{} infers the user's design intent as they are designing and presents users with questions to make them reflect on their decisions. All interactions start from user decisions to maximize their agency. 

Users in our study (N = 12) report that the resulting objects are better aligned with what they wanted to make when comparing \name{} to a genAI workflow. They could reflect on decisions made, supporting informed decisions for this workflow\old{}.

\end{abstract}

\ccsdesc[500]{Human-centered computing~Interactive systems and tools}
\ccsdesc[300]{Applied computing~Computer-aided design}

\keywords{Design reasoning, computer-aided design, digital fabrication, human-AI interaction, design intent, reflection, user agency}

\begin{teaserfigure}
  \includegraphics[width=\textwidth]{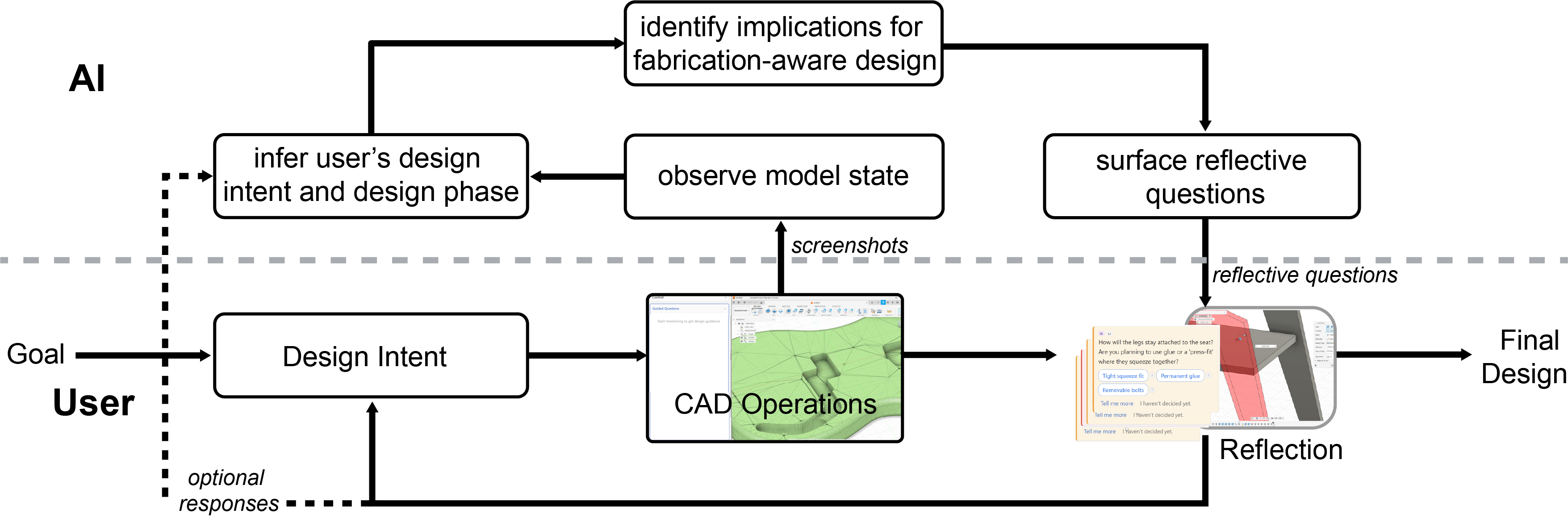}
  \caption{The user (bottom) follows a conventional CAD workflow, incrementally shaping geometry and revising design intent. In parallel, \name{} observes these actions to infer user intent and design phase based on screenshots, and identifies fabrication implications. \name{} surfaces reflective questions at critical moments to make implicit decisions explicit and help users scaffold the development of their intent. The assumption is that both the user and \name{} figure out the design intent in tandem. \old{} \RR{Our study illustrates how such reflection supports informed fabrication decisions during modeling.}}
  \Description{A diagram illustrating how \name{} observes the user's CAD modeling activities and surfaces reflective questions about fabrication decisions throughout the design process.}
  \label{fig:teaser}
\end{teaserfigure}

\maketitle

\section{Introduction}
When designing in CAD (Computer-Aided Design software) for fabrication, every decision shapes the fabricated artifact's design. These decisions require expertise. To address this challenge, “fabrication-aware design” interfaces~\cite{bermano_state_2017} embed fabrication constraints into the modeling workflow, reducing the expertise required to produce functional designs. Examples include \textit{Kyub}~\cite{baudisch_kyub_2019} and \textit{FlatFitFab}~\cite{McCrae_Umetani_Singh_2014} for laser cutting, \textit{Bridging the Gap}~\cite{Dumas_Hergel_Lefebvre_2014} and \textit{Stress Relief}~\cite{Stava_Vanek_Benes_Carr_Měch_2012} for 3D printing, and \textit{Plushie}~\cite{Mori_Igarashi_2007} for textile design. By simplifying fabrication reasoning within workflows, these approaches make fabrication accessible. AI-driven tools enable new possibilities for fabrication-aware design by proposing solutions, resolving constraints, and optimizing geometry for users~\cite{Faruqi_Mueller_2025, Yi_2026, Takahashi_Matsumura_2025, Liu_2023}. While reducing barriers to fabrication has benefits, these approaches take decisions away from designers, making it harder to articulate the reasoning behind their designs.

Reduced agency results in designers becoming disconnected from the decisions that influence the final object. As shown in Figure~\ref{fig:teaser}, reasoning unfolds as an iterative process built from decisions that continually refine design intent during the creative process. These decisions are negotiated in relation to one another rather than in a fixed sequence, so-called “reflection-in-action”~\cite{Schön_1983}. Because this reasoning unfolds through decisions that are only visible in their effects on the artifact, its underlying rationale can be difficult to reconstruct in hindsight~\cite{cheng2026lost}. Current tools and approaches for supporting fabrication reasoning facilitate reflection after design (reflection-on-action~\cite{Schön_1983}), such as during fabrication~\cite{Turakhia_Jiang_Liu_Leake_Mueller_2022} or when comparing fabrication workflows~\cite{feng2026}.
Instead, we provide support during the design process, when consequential trade-offs arise. Prior work has explored the value of asking questions rather than providing answers in AI-assisted workflows, showing that prompting users to reason through decisions leads to greater engagement with the underlying reasoning~\cite{danry2023askme}. This is especially critical in design, where designers start with general goals and a vague intent which evolves through design. Fabrication-related decisions are made \textit{during modeling}, not in advance or in hindsight. This creates an opportunity to support reflection as these decisions emerge during the modeling process.

In this paper, we use AI to scaffold designers' decision-making in CAD. Instead of making decisions for the designer, AI asks questions during the process to prompt users to reflect. We introduce \name{}, an AI-based reflection tool to support designers in making informed fabrication decisions. \name{} infers emerging design intent, running parallel to a user's conventional CAD environment. It presents targeted questions during modeling, giving designers opportunities to reflect on decisions and consider implications, such as what fabrication processes to use, the interplay between kerf and fit in joints, or how a softer material may lead to deformation. \name{} surfaces decisions implicit in users' modeling actions as well as fabrication considerations they have not explicitly considered, allowing designers to choose whether and how to respond. When designers want more context for a decision, \name{} offers a “tell me more” option to expand on the relevant fabrication implications. Because \name{} runs \textit{parallel} to users' CAD environments, it seamlessly integrates with their workflows from concept to fabrication.

We found that designers in our study (N = 12) using \name{} reported more explicit reasoning about their fabrication decisions and \old{}\RR{a stronger sense of ownership over those decisions} compared to when they used a generative AI design tool. These findings show how AI can play different roles in design decision-making and highlight trade-offs between generating design outcomes and scaffolding users' fabrication reasoning. This work has implications for designing AI-assisted CAD tools that preserve users' agency while supporting them in making informed fabrication decisions.

%

\section{Walkthrough}
Alex, a product designer, is modeling a stool in Fusion 360. We will walk through how Alex is figuring out their design using \name{}.

\begin{figure}[h]
  \centering
  \includegraphics[width=\linewidth]{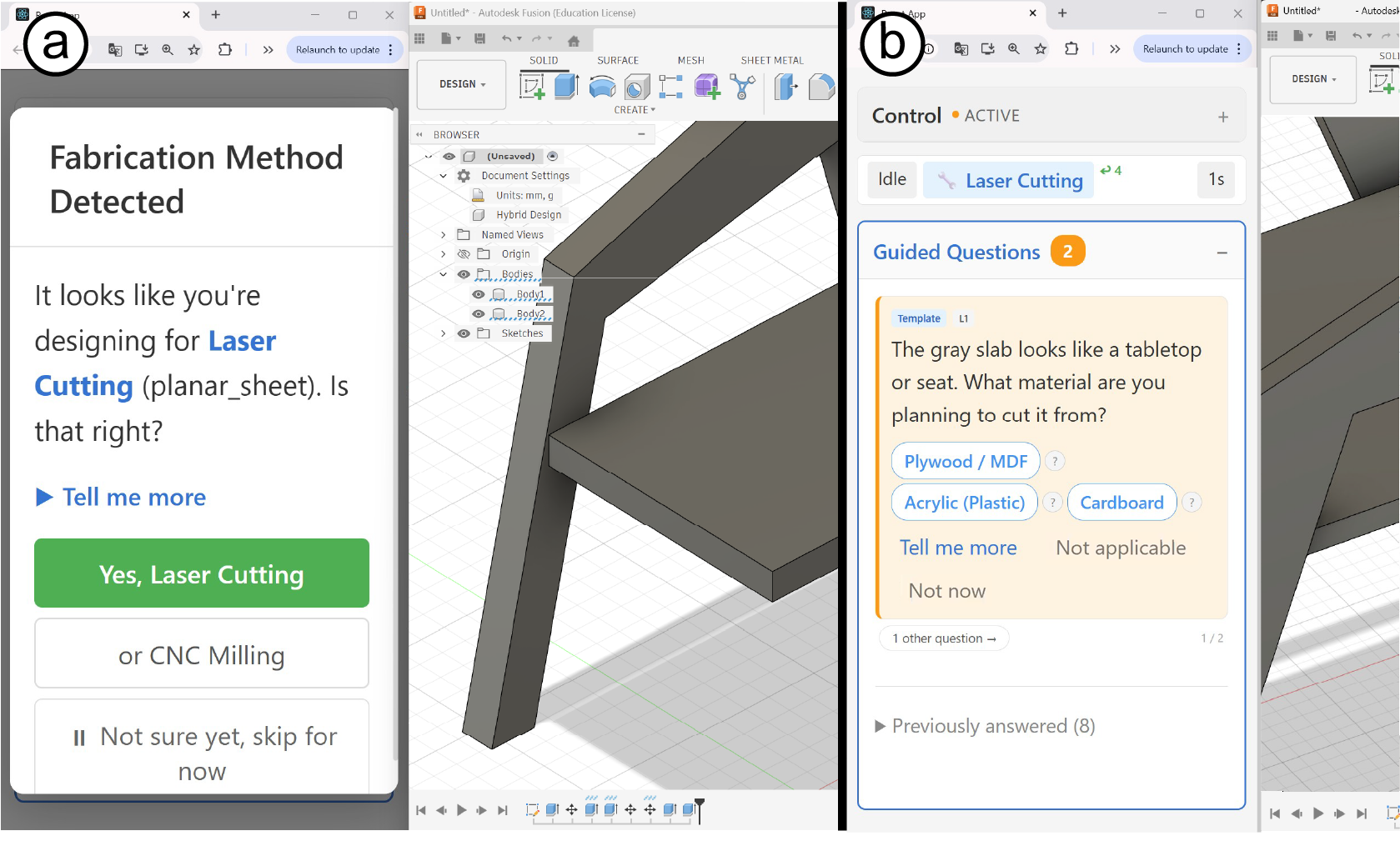}
\caption{
  \name{} during a CAD session. (a) \name{} infers Alex intends to use sheet-based fabrication and asks whether they are designing for laser cutting or CNC milling. (b) Upon confirmation, \name{} prompts them to consider specific materials.
  }
  \label{fig:walkthrough1}
\end{figure}

\textit{\textbf{Inferring fabrication direction.}} Alex begins by shaping the stool in Fusion 360. \name{}, running alongside the CAD tool, checks in: \textit{``It looks like you're designing for Laser Cutting or CNC milling, is that right?”} (Figure~\ref{fig:walkthrough1}a). The prompt nudges Alex to reflect on whether the design is intended for sheet-based fabrication. Alex had loosely considered 3D printing based on previous experience. Alex thinks about it and commits to laser cutting.

\textit{\textbf{Specifying material.}} As Alex begins shaping the seat, \name{} asks: \textit{``The gray slab looks like a tabletop or seat. What material are you planning to cut it from?''} (Figure~\ref{fig:walkthrough1}b). The quick replies present common laser-cutting materials such as \textit{Plywood / MDF}, \textit{Acrylic}, and \textit{Cardboard}, prompting Alex to consider what physical sheet it will be made from. The question prompts Alex to consider that the choice of materials will shape decisions about thickness, strength, and assembly. After checking what materials are available, Alex selects \textit{Plywood / MDF}.

\begin{figure}[h]
  \centering
  \includegraphics[width=\linewidth]{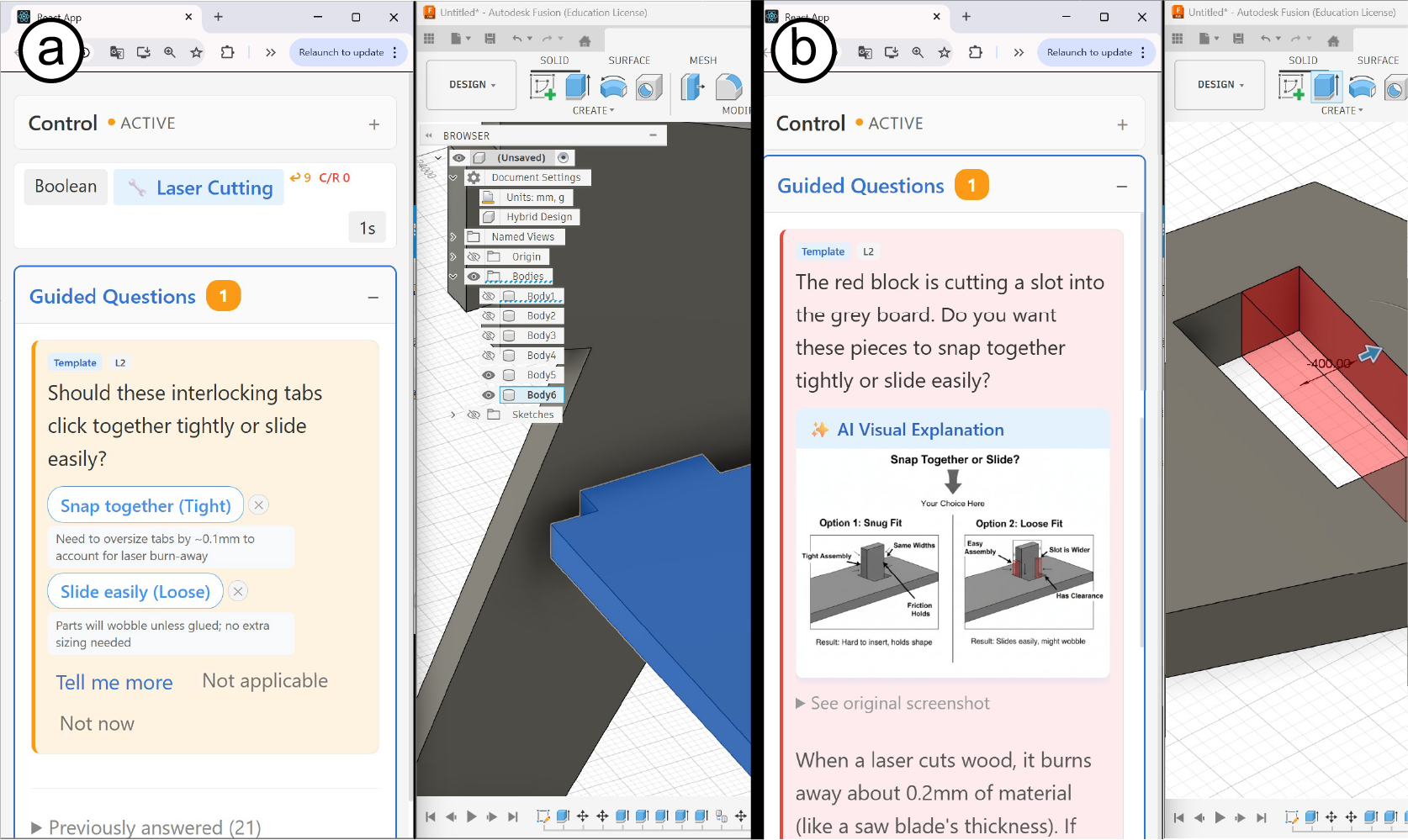}
\caption{
(a) \name{} asks whether the interlocking tabs should snap together tightly or slide easily, prompting Alex to consider the intended fit of the joint. (b) While Alex adjusts the slot geometry in more detail, \name{} surfaces a follow-up question and provides a visual explanation.
}
  \label{fig:walkthrough2}
\end{figure}

\textit{\textbf{Joint fit.}} Alex starts constructing the stool by inserting joints. \name{} prompts: \textit{``Should these interlocking tabs click together tightly or slide easily?''} (Figure~\ref{fig:walkthrough2}a). Alex is in flow and ignores the question. Later, while adjusting one joint, a more specific follow-up prompt appears: \textit{``The red block is cutting a slot into the gray board. Do you want these pieces to snap together tightly or slide easily?''} (Figure~\ref{fig:walkthrough2}b). Alex selects \textit{Tell me more}. The explanation compares tab-slot joints, shows how the  geometry needs to change, and prompts Alex to consider whether other parts in the stool should follow the same logic. Alex decides that the pieces should snap together tightly and adjusts the slot dimensions accordingly.

\begin{figure}[h]
  \centering
  \includegraphics[width=\linewidth]{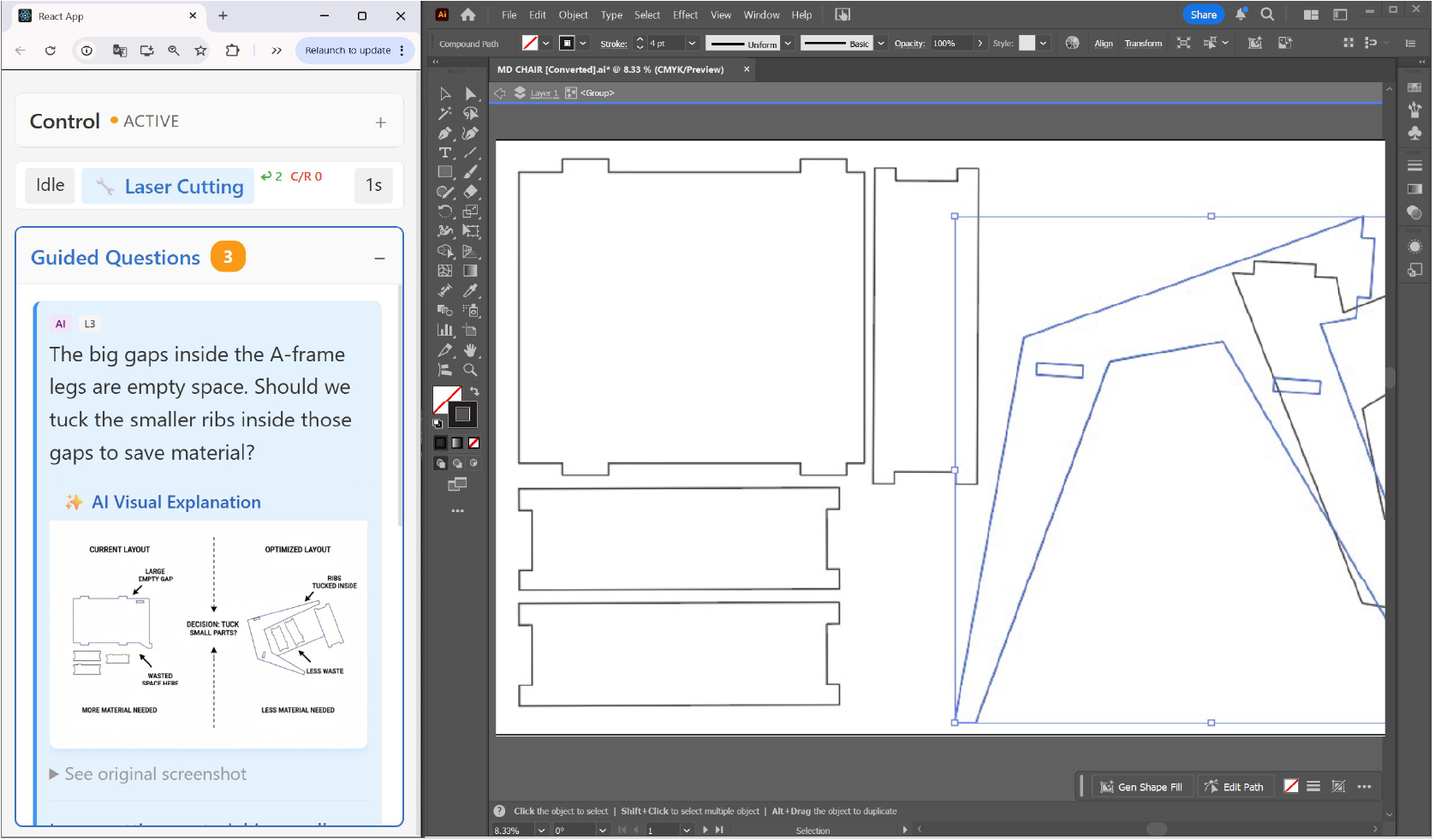}
  \caption{After exporting the SVG, Alex uses Adobe Illustrator, \RR{and} \name{} notices that the large A-frame piece leaves substantial empty space on the sheet and suggests nesting smaller parts inside it to improve material efficiency.
  }
  \label{fig:walkthrough3}
\end{figure}

\textit{\textbf{Nesting.}} After exporting to Illustrator, Alex nests the SVG outlines for laser cutting. \name{} notices that a piece leaves unused space: \textit{``The big piece leaves a lot of empty space on the board. Do you want to fit smaller parts inside its legs to save wood?''} (Figure~\ref{fig:walkthrough3}). Alex moves several smaller parts into that space.

\name{} does not prescribe solutions. It raises questions about fabrication decisions it identifies from Alex's ongoing modeling, giving Alex context to consider while designing.

While \name{} is constantly learning from Alex's CAD operations and decisions, Alex is going through the same exercise, refining their design as they go. \name{} asks the questions to figure out what Alex wants. These questions give Alex opportunities to articulate and refine those decisions. Even when Alex ignores \name{}, it continues to figure out the logic behind Alex's decisions, giving Alex the ability to use their familiar CAD operations when in flow. It even continues to follow the same logic as Alex switches between CAD tools (here Adobe Illustrator and Fusion~360), working on the same design.

\section{Related Work}
This work builds on related work in design reasoning and reflection, AI-assisted design, and scaffolding reasoning.

\subsection{Design Reasoning and Reflection}

Design is an inherently ``wicked'' problem~\cite{Rittel_Webber_1973}. Unlike ``tame'' problems where there is a clear objective, design problems resist definitive formulation: \emph{``In order to describe a wicked-problem in sufficient detail, one has to develop an exhaustive inventory of all conceivable solutions ahead of time''}~\cite{Rittel_Webber_1973}. The full space of goals, constraints, and solution criteria is rarely determined in advance; rather, it emerges through the act of designing itself~\cite{Dorst_Cross_2001, Cross_2006}. Consequently, design practice involves ongoing interpretation and reinterpretation, as designers continuously revise their understanding of both the problem and the solution~\cite{Dorst_Cross_2001}. \citet{Schön_1983} describes this process as \textit{reflection-in-action}, where designers constantly reflect on and evaluate their current artifact to determine their next actions (in contrast to \textit{reflection-on-action} in hindsight). They take action, observe the consequences produced by the evolving artifact, and use this feedback to reshape their understanding of the design problem. Rather than first defining a problem and then solving it, designers iteratively refine both problem and solution as the design progresses~\cite{Dorst_Cross_2001}. Empirical studies of designer behavior further demonstrate how the problem and solution spaces in design processes co-evolve~\cite{Suwa_Gero_Purcell_2000, lawson1979cognitive}, often in ways that are tacit and only revealed through the act of designing~\cite{polanyi1967tacit}.

\begingroup
\looseness=-1
\widowpenalty=10000
The timing and structure of the designer's reflection are critical for the evolution of problems and solutions in design workflows. \citet{Razavian_Tang_Capilla_Lago_2016} show how \emph{external reflections}, or feedback, critiques, and questions from an external source, prompt deeper reconsideration of design assumptions among design students. In this context, feedback does not merely evaluate a design after completion; it externalizes the designer’s reasoning, reveals implicit assumptions, and enables comparison between competing design alternatives~\cite{Wang_Li_Tong_Hui_2026, feng2026}. \citet{Dow_Glassco_Kass_Schwarz_Schwartz_Klemmer_2010} demonstrate how providing continuous feedback, particularly on parallel design alternatives, enhances the design process by prompting designers to compare different solutions and identify shortcomings in their reasoning. Such comparisons encourage designers to revisit initial assumptions, refine emerging design goals, and iteratively restructure the problem~\cite{Wang_Li_Tong_Hui_2026}.
\citet{E_2024} conducted a Wizard-of-Oz study with novice designers to explore how unlimited in-action feedback (as compared to one-time on-action feedback) can improve the design quality of the final artifact.

These findings indicate that feedback is most valuable when integrated into the design process, supporting reflection as designers reason through their decisions. This perspective aligns with work describing design as a reflective conversation, where interaction with an evolving artifact can shape how designers reflect on and develop their ideas~\cite{Jung_Martelaro_Hoster_Nass_2014}.
\par
\endgroup

\subsection{AI-Assisted Design Tools}

AI is increasingly used to automate steps in design workflows that designers previously performed manually. In CAD environments, systems such as \textit{DeepCAD}~\cite{Wu_2021_ICCV} learn parametric construction sequences from modeling histories, while \textit{Text2CAD}~\cite{Afzal_Ali_Khan_Sheikh_Sinha_Stricker_2024} converts natural language descriptions into modeling operations. Generative tools such as \textit{3DALL-E}~\cite{Liu_2023} further provide design suggestions based on the user's current model state. AI has also been applied to fabrication workflows: for example, \textit{MechStyle}~\cite{Faruqi_Mueller_2025} enables users to stylize 3D printable models using generative AI while maintaining structural integrity through mechanical simulation. In both cases, these tools automate intermediate steps that designers would otherwise work through manually, making the process faster but bypassing some of the reasoning that connects intent to outcome.

However, when intermediate steps are bypassed, designers may stop critically evaluating the results they receive, a pattern well documented in research on automation complacency~\cite{Parasuraman_Manzey_2010}. Users frequently accept AI suggestions without critical evaluation, even when those suggestions are incorrect~\cite{Bucinca_2021}, and AI-generated auto-complete suggestions have even been shown to shift users' opinions on topics like the death penalty~\cite{Williams-Ceci__2026}. When AI provides both a recommendation and its rationale simultaneously, users are less likely to form independent judgments~\cite{Gajos_Mamykina_2022}. Proactive AI assistance has been shown to disrupt reasoning processes and shift attention from understanding to task completion~\cite{Pu_2025}, while exposure to generative AI outputs can narrow the range of alternatives designers consider~\cite{Wadinambiarachchi_2024}. Increasing automation may also erode design skills and reduce opportunities for reflection over time~\cite{Shukla_2025}.

These challenges are particularly important in fabrication-aware CAD, where modeling decisions have direct physical consequences. Fabrication knowledge is fundamentally experiential; professionals depend on a tacit understanding of material behavior, process development, and machine control, which cannot be fully captured in automated workflows~\cite{Hirsch_Benabdallah_Jacobs_Peek_2024}. This expertise develops gradually through repeated engagement with materials, machines, and fabrication processes~\cite{Benabdallah_2021, batra2026convivial}. When fabrication decisions are automated, designers may create functional artifacts without engaging with the underlying reasoning. If conditions change, such as the use of different materials, machines, or assembly requirements, designers lacking this experiential knowledge may struggle to adapt~\cite{batra_composing_2025}.

\subsection{Scaffolding Reasoning}

Rather than automating decisions, an alternative approach is to scaffold the reasoning process by designing tools that prompt users to think through their decisions. Scaffolding, rooted in constructivist learning theory, refers to instructional strategies that help learners bridge the gap between their current abilities and desired competencies by providing structured guidance without fully completing the task for them~\cite{Wood_Bruner_Ross_1976}. Rather than replacing the user's reasoning, scaffolding supports the development of reasoning by structuring the problem-solving process and making intermediate reasoning steps explicit to the user.

In programming, \textit{CoLadder}~\cite{Liu_CoLadder_2024} structures code generation by decomposing tasks into smaller steps. \textit{DBox}~\cite{Ma_Wang_Zhang_Ma_Wang_2025} scaffolds algorithmic problem-solving by allowing learners to lead the decomposition process while the tool prompts critical thinking and cognitive engagement with thought-provoking questions. In writing, \textit{CharacterChat}~\cite{Buschek_2021} guides users through conversational interaction to articulate and refine their ideas. \textit{Friction}~\cite{Zhang_Friction_2025} structures reflective revision by breaking feedback into units and guiding users through reflection before making edits. \textit{Jamplate}~\cite{Xu_Jamplate_2024} integrates reflection prompts directly into a digital whiteboard, encouraging designers to reflect on their ideas in context. In qualitative studies, presenting AI output as questions instead of recommendations has been shown to help users reason more accurately~\cite{danry2023askme}. These findings align with learning science research showing that requiring users to engage with a problem independently before receiving guidance can encourage deeper reasoning about the task, even when initial attempts are unsuccessful~\cite{Kapur_2016}. Such approaches often draw on the concept of the Zone of Proximal Development, where support is provided only to the extent necessary to help learners progress beyond their current abilities~\cite{Chaiklin_2003}.

In design, recent work has explored how tools can support designers' metacognitive awareness during the design process itself. \citet{Yang_Feng_Zhao_Kalantari_2024} showed that surfacing designers' own affective responses can prompt reflective exploration. Closest to our work, \citet{Gmeiner_Luo_Wang_Holstein_Martelaro_2025} explored metacognitive support agents for human-AI co-creation, while \citet{Gmeiner_Holstein_Martelaro_2025, Gmeiner_Thompson_Fitzmaurice_Matejka_2026} investigated how multimodal real-time observation and interaction techniques can ground AI assistance in users' ongoing work. These works share our interest in in-action reflective support, but they focus on metacognitive support and real-time agent interaction more broadly. In contrast, our work focuses on fabrication-centric CAD, where the goal is to surface fabrication-specific questions about materials, joints, structure, and process constraints as design intent emerges through modeling, so that designers can iteratively refine both their reasoning and the design itself. In fabrication contexts, \textit{The Reflective Maker}~\cite{Turakhia_Jiang_Liu_Leake_Mueller_2022} monitors physical making activities in real time and surfaces reflection prompts at key moments, supporting skill development. Related work in human-robot collaborative design further suggests that intelligent design partners also shape how creative space and agency are negotiated during the design process~\cite{Law_Jeong_Kwatra_Jung_Hoffman_2019}. \citet{feng2026} have shown that novice designers often commit early to a single fabrication workflow and seldom consider alternatives, even when another approach may better align with their intent. Existing tools primarily address this through automation or visual comparison, rather than prompting designers to articulate and reflect on fabrication reasoning during modeling. \name{} seeks to address this gap by monitoring modeling behavior during CAD and surfacing questions at decision points, thereby scaffolding reasoning throughout the design process.

\section{Formative Study}
\begin{figure}[h]
\centering
\includegraphics[width=\linewidth]{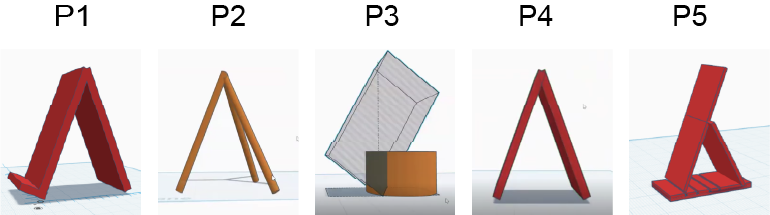}
\caption{Phone stands designed during the formative study.}
\label{fig:formative}
\end{figure}

We conducted a formative study to examine how fabrication considerations enter designers' reasoning during CAD modeling and how designers revisit decisions as their designs develop. Participants designed a phone stand in Tinkercad (up to 45 min) while thinking aloud~\cite{solomon_think_1995}. Figure~\ref{fig:formative} shows their models. We examined participants' verbalized reasoning together with their modeling actions and compared recurring behaviors across participants. This analysis identified four patterns that informed the design of \name{}: 1)~fabrication intent develops through modeling, 2)~designers move between execution and reflection, 3)~visible geometry receives more attention than less visible fabrication consequences, and 4)~designers revisit decisions when consequences become apparent.

\textbf{Participants.} We recruited five participants (all female; mean age = 23.8 years). Table~\ref{tab:participant} summarizes their experience.

\begin{table}[h]
\centering
\small
\begin{tabular}{p{0.5cm}p{2.5cm}p{4.5cm}}
\toprule
\textbf{ID} & \textbf{Background} & \textbf{CAD \& Fabrication Exposure} \\
\midrule
P1 & Electronic Arts & Tinkercad, 3D print, laser-cut (~1 yr) \\
P2 & Design Technology & Maya, mainly virtual design (~1 yr) \\
P3 & CS & Introductory fabrication course (~2 m)\\
P4 & CS & Introductory fabrication course (~2 m)\\
P5 & CS & 3D modeling for PCB enclosures (~1 yr) \\
\bottomrule
\end{tabular}
\caption{Participant backgrounds and fabrication experience.}
\label{tab:participant}
\end{table}

\subsection{Findings and Design Implications}

\textbf{\textit{Fabrication intent becomes more concrete through modeling.}} P2 and P3 initially explored the empty workspace by rotating the viewport and orienting themselves within the tool (for 55 and 149 seconds, respectively), using this time to gradually form a design direction rather than starting with a clear fabrication intent. P2 noted, \textit{``at the beginning, I don't have a really concrete idea of what it should look like,''} and P3 similarly reflected, \textit{``I didn't know what to do, at the start.''} Participants continued to add structural and fabrication features in response to what fabrication constraints they encountered, rather than planning them in advance. For instance, P5 did not plan the joint mechanisms or stabilizing grooves. Only after constructing the basic support structure did they realize the need for an adjustable tilt angle and later added sinks to prevent the phone from sliding. The takeaway from these observations is that \name{} should infer design intent from ongoing modeling and update its interpretation as the design develops.

\textbf{\textit{Designers move between execution and reflection.}} P2 and P3 periodically stepped away from modeling to articulate what they were doing and how they wanted to proceed. P2 paused mid-session to recognize that earlier steps had complicated the current task, explaining that \textit{``making three sticks together is a little bit confusing,''} before planning their approach. P3 similarly verbalized their design thinking, noting \textit{``I'm just trying to go through my thoughts about how a phone stand should look''} before articulating a detailed rationale for positioning the phone at a 45-degree angle. These moments show that reflection and execution occur throughout the modeling process. Based on this, we design \name{} to persist questions during modeling and let designers respond at their discretion.

\textbf{\textit{Designers prioritize visible geometry over less visible fabrication consequences.}} When adjusting geometry, P1 and P2 each prioritized visual appearance over fabrication constraints. P1 evaluated whether the result looked like \textit{``a piece of things instead of a box''} without accounting for how material thickness might influence fabrication workflow choices. P2 changed component dimensions based on whether the object seemed \textit{``too fat,''} making decisions guided by appearance rather than material or structural needs. P3 used a phone-shaped model to subtract from a cylinder to create a cavity for a real phone. Later, they changed the dimensions based on appearance, without considering that the resulting cavity would be the same size as the phone, leaving no clearance for insertion. P4 showed a related pattern when constructing the phone-resting ledge, adjusting its height by eye, later reflecting that they \textit{``didn't make sure that the ledge was the right height''}. CAD made these geometric properties immediately visible, while fabrication consequences such as material behavior and fabricability received less attention. From these insights, we design \name{} to connect fabrication considerations to the visible geometry involved in the designer's current decisions.

\textbf{\textit{Reflections are triggered by obstacles.}} As seen with P1, P2, and P3, reflection during modeling was prompted by immediate obstacles. P3 used undo after unexpected Boolean results, revisiting parameters after the fact. P1 encountered a similar moment of revision: struggling to position a component precisely, P1 noted \textit{``it's a little bit hard to change the precision of this, and also the height of it.''} P4 identified that a sharp-angled seam would cause problems during fabrication. They tried to add a cover piece to resolve it. However, lacking the modeling skills to address the joint geometry, they made a brief attempt before abandoning it and moving on. After grouping all components, P5 discovered that the sink slots had unintentionally split the base platform into separate pieces. P5 recognized this consequence only after completing the operation and needed several undo steps to recover. These cases show how participants revisited design decisions once their consequences became visible, while limited fabrication or modeling knowledge constrained how they could respond.

These observations motivated us to have \name{} surface fabrication considerations during modeling and retain unresolved questions so designers can revisit them as the design develops.

\section{\name{}}
Building on the formative study findings, this section lays out the design decisions and technical foundation of \name{}. Figure~\ref{fig:panel-overview}a shows the interface in a browser tab. 

Two modules make up the ongoing workflow of \name{}: the \textit{Intent Inference (II)} module interprets the designer’s CAD activity and infers design intent from their operations, while the \textit{Reflective Prompting (RP)} module generates questions. A \textit{Final Fabrication Check} runs when the designer ends the session, reviewing fabrication constraints and unresolved questions before fabrication. Both modules rely on Google’s Gemini (gemini-3-flash-preview) to interpret screenshots and generate structured outputs: the II-module uses Gemini to describe the designer’s action and classify the fabrication method, while the RP-module uses Gemini to generate questions. These modules support a workflow in which inferred intent, accumulated user decisions, and question delivery are continuously updated. The general assumption is that when the II-module has successfully reconstructed the user’s intent, this aligns with the user having clarified their own design through reflective design. The Knowledge State (KS) is a singleton log of all inferred knowledge and responses to reflective questions. The Final Fabrication Check uses the resulting design state and unresolved questions in the KS to review remaining fabrication concerns before fabrication.

\subsection{User Interface}

\begin{figure}[h]
  \centering
  \includegraphics[width=\linewidth]{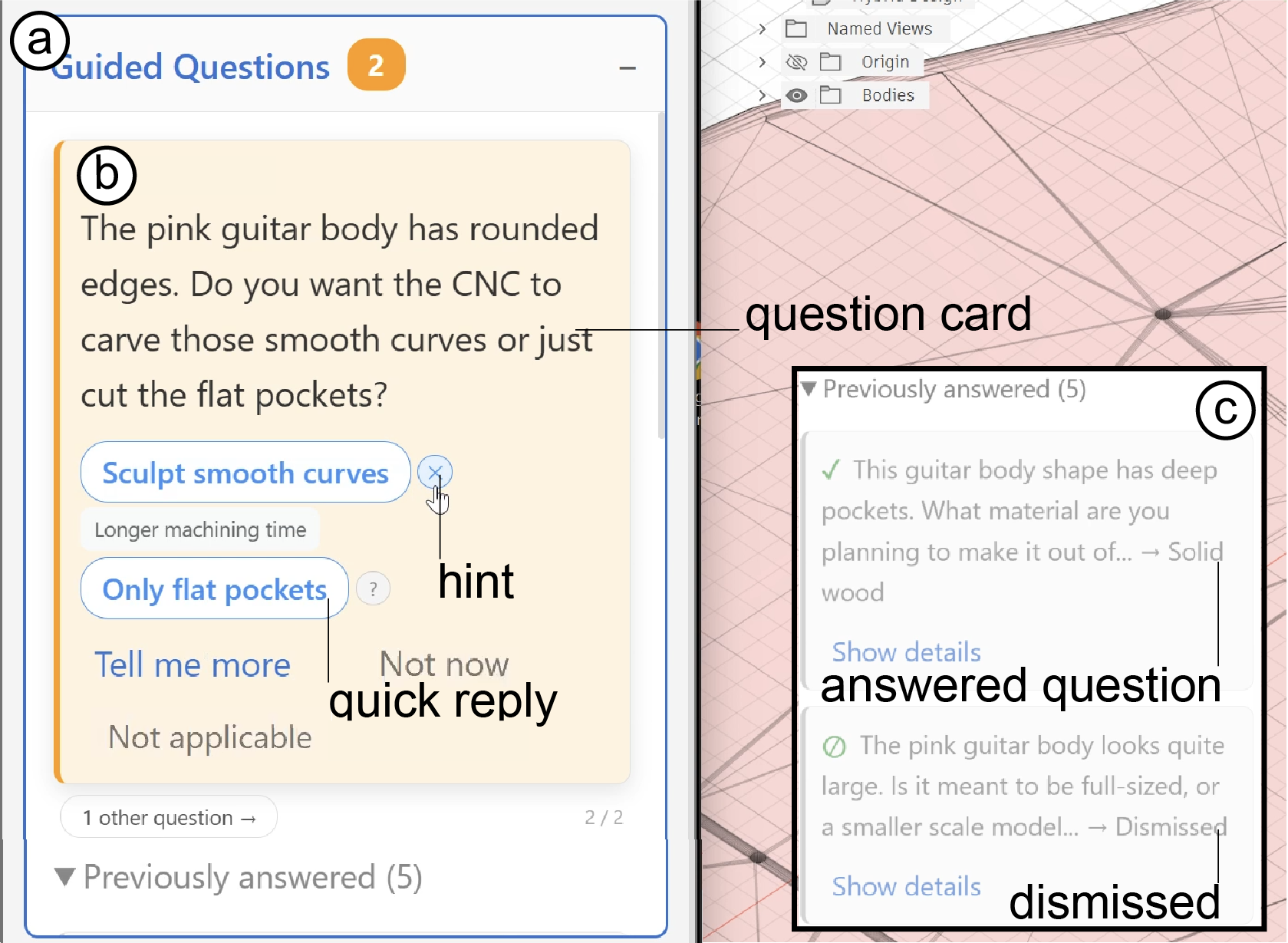}
  \caption{The \name{} UI. 
    (a)~The panel runs alongside the designer's CAD application. 
    (b)~Each question card contains quick-reply buttons and a question mark beside each button previews implications of that reply. 
    (c)~Answered and dismissed questions collapse into ``Previously answered''. }
  \label{fig:panel-overview}
\end{figure}

\name{} displays questions, each with a set of quick-reply buttons (Figure~\ref{fig:panel-overview}b). Each quick-reply option includes a tip button which explains fabrication consequences that decision would entail. Questions fade after 90 seconds, keeping the panel from accumulating stale prompts. Designers can revisit previous questions as they remain visible in a collapsed ``history'' section (Figure~\ref{fig:panel-overview}c).

To accommodate different levels of expertise, each question supports three levels of progressive disclosure. By default, the card shows the question with a ``Tell me more'' button. Selecting ``Tell me more'' expands the card to show an AI-generated explanation diagram (using gemini-2.5-flash-image) that annotates the last screenshot, highlighting affected geometry. Selecting ``Learn more'' within the expanded view generates a longer text explanation. This layered structure lets the designer choose how deeply to engage.

\subsection{Intent Inference (II) Module }

The II-module interprets what the designer is doing and predicts how it will be fabricated. The module sends the current and previous screenshots to Gemini (prompt in Appendix~\ref{app:prompts}), which returns a structured summary: a description of what the designer changed, a list of visible parts, and an assessment of how this could be fabricated. These summaries accumulate into a log that provides context for subsequent observations and is passed along with each call. The RP-Module progressively infers finer-grained design intent through guided questions and the designer's responses. 

To collect screenshots, \name{} registers listeners on mouse and keyboard events. Each click triggers a screenshot on release. Drag operations and scroll events, which span a longer duration, trigger capture after a pause in activity (500 ms), allowing the viewport to settle. Undo and redo keystrokes trigger capture, as they represent explicit reversals of decisions. \old{} \RR{Ideally, \name{} observes modeling changes in real time, but AI inference takes approximately 2.7 seconds. Therefore, sending requests at intervals shorter than 2.7 s would overflow the buffer. There is little benefit to re-processing unchanged screenshots. \name{} compares each screenshot with the last accepted screenshot after resizing them to fit within $640 \times 360$ pixels. A screenshot meets the difference criterion when at least 10\% of the RGB channel values differ by more than 30 from the last accepted screenshot. We compared thresholds of 5\%, 10\%, and 15\% (Appendix~\ref{app:threshold-sensitivity}) and selected 10\%, which yielded median observation intervals of 1.8–4.8 s.}

Gemini analyzes screenshots, supplemented by the last 5 log entries as context. \RR{\name{} focuses on three fabrication methods commonly used in makerspaces: 3D printing, laser cutting, and CNC milling.} Geometric cues (such as planar panels for laser cutting, or volumetric complexes for 3D printing) inform this classification (Appendix~\ref{app:geometric-cues} has a list). The prompt instructs the model to preserve the current classification unless the geometry has clearly shifted, preventing abrupt changes.

Once a fabrication method is classified, \name{} prompts the user to consider whether this method aligns with their intent. Upon confirmation, \name{} focuses more narrowly on that method’s constraints and trade-offs. If the geometry indicates a different method later, \name{} resurfaces the prompt. Accepting the change resets previously accumulated knowledge to avoid lock-in.

\subsection{Reflective Prompting (RP) Module }
\begin{figure}[h]
\centering
\includegraphics[width=\linewidth]{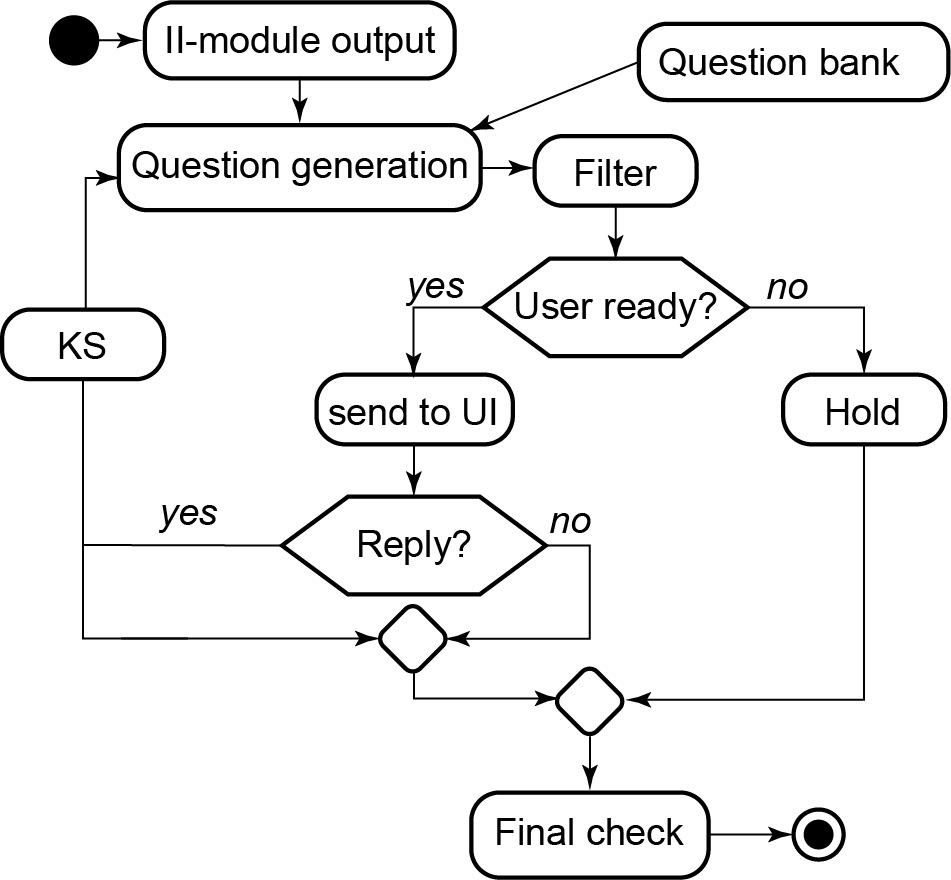}
\caption{Reflective prompting workflow in \name{}. \RR{Based on inferred design intent and the Knowledge State, the RP-module generates, filters, and delivers reflective questions. Designers' responses update the Knowledge State to inform subsequent questions.}}
\label{fig:prompting-flow}
\end{figure}

\name{} surfaces questions at the level of depth the user is designing at. The RP-Module operates as an iterative workflow (Figure~\ref{fig:prompting-flow}). The RP-Module receives output from the II-module and pulls a summary from the Knowledge State, generates candidate questions, filters and buffers valid questions over time, and delivers a small batch of questions to the user interface. As the designer answers, ignores, or dismisses questions, these outcomes update the Knowledge State. Questions are organized into three depth levels for each fabrication method, progressing from fundamental decisions (depth~1), to workflow-specific parameters (depth~2), to structural concerns (depth~3). 

\RR{These levels allow \name{} to build on earlier fabrication decisions when introducing specific considerations. For example, choosing a material for laser cutting informs subsequent questions about sheet thickness and joint fit. Since designers may have already considered different aspects of fabrication, we provide novice and expert modes that vary where reflection begins. In novice mode, \name{} progressively introduces deeper questions as designers establish earlier decisions. Expert mode allows designers who have considered basic choices to focus directly on depth-3 questions.}

\paragraph{Question Bank} 
To generate the right kind of questions, the RP-module passes a question bank as context with its prompt (Appendix~\ref{app:prompts}). These are 25 hand-coded questions based on personal experience and observations in our formative study; the full list is included in Appendix~\ref{app:templates}. These templates encode fabrication decisions, such as kerf compensation in laser cutting or grain direction in carpentry. Each template is tagged with a depth level and a decision category (material, joint, structure, or process). For example, a depth-1 laser cutting \old{}\RR{template uses visible flat panels as a cue to ask about material choice:} ``What material are you planning to cut?''\old{}\RR{ with replies such as} plywood, acrylic, and cardboard.

\paragraph{Knowledge State.} 
\name{} stores inferred context in the Knowledge State. It maintains three records---decisions, question history, and depth-level locks---which are summarized and fed into each generation cycle (Figure~\ref{fig:prompting-flow}). \textit{1)~Decisions} is a map of the designer's established choices (e.g., \texttt{material\_type: wood}, \texttt{thickness\_mm: 6}). \textit{2)~Question history} records every question's outcome: answered (with the selected reply), ignored, or dismissed (closed manually). \textit{3)~Depth-level locks} track which depth has been reached. When a quick reply carries substantive decision content (other than ``Not sure yet''), that depth level is marked as answered.

\paragraph{Question Generation.} 
Gemini uses the template questions as context\old{}\RR{. It} can either adapt them or generate new questions \old{}\RR{at the same level of abstraction as decisions for the current fabrication method}. When it recognizes a concern already represented in the question bank, it adapts that example to the current design context. \RR{The prompt directs Gemini to derive follow-up questions from decisions the designer has just made, for example, asking about grain orientation once the designer selects wood.}

The prompt is designed around two principles. First, questions should be grounded in what the designer sees: referencing specific visible geometry (e.g., ``the red block'') rather than abstract terminology, so that  designers can connect the question to what they see in front of them. Second, quick replies should represent distinct options rather than a yes/no confirmation, so that every response moves the designer toward an actionable fabrication decision.

\subsection{Final Fabrication Check}

\begin{figure}[h]
  \centering
  \includegraphics[width=\linewidth]{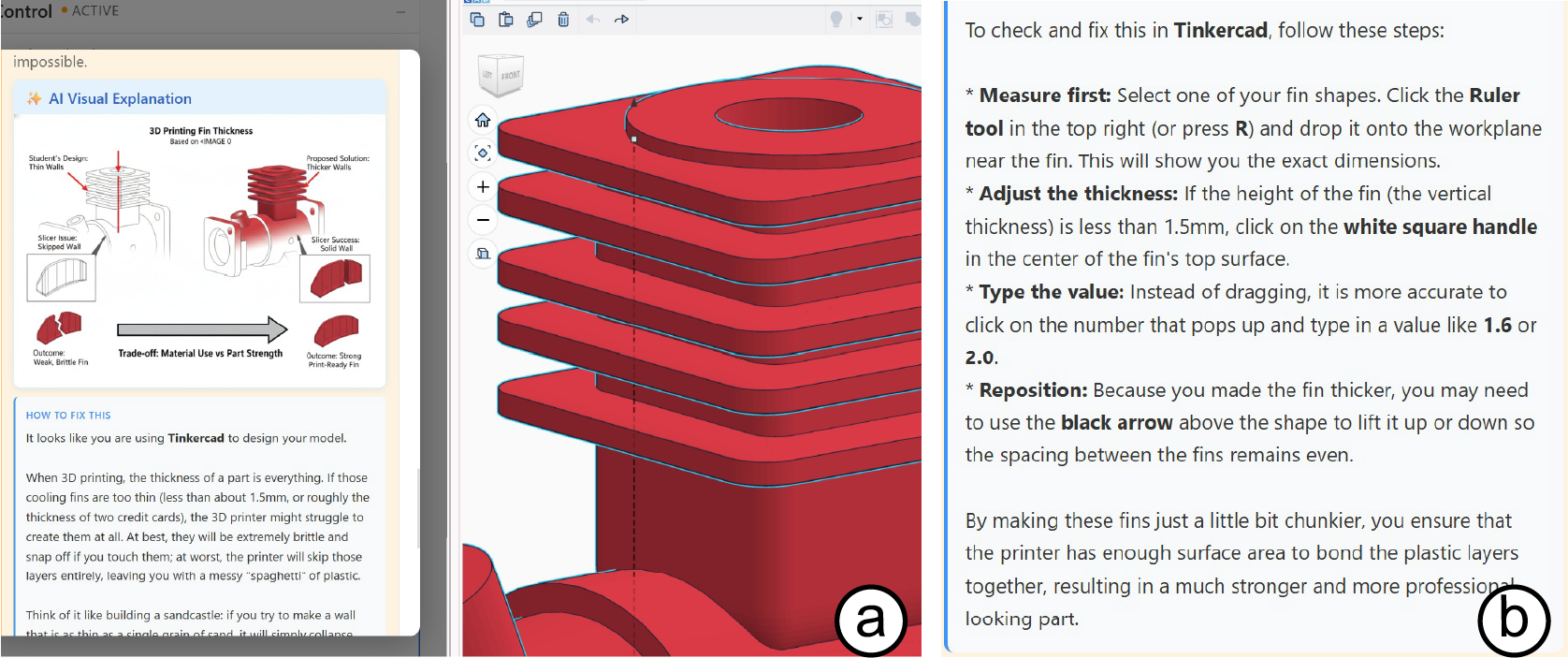}
  \caption{On-demand guidance from the Final Fabrication Check. (a)~ \name{} generates a visual explanation that connects fabrication concerns to the affected geometry while preserving the current CAD context.
  (b)~\name{} identifies the active CAD environment and provides tool-specific steps for modifying the geometry, shown here for adjusting fin thickness in Tinkercad.}
  \label{fig:final_check}
\end{figure}

When the designer ends the session, \name{} performs a final check for configured fabrication constraints and unresolved questions. All ambiguous design and fabrication intent, which is still unspecified for \name{} needs to be verified at this point. This last check helps users review any open decisions and increase the chances of successful fabrication. \name{} opens a review panel populated with two categories of fabrication concerns (Figure~\ref{fig:final_check}). The first category assesses physical fabricability, while the second brings back unresolved historical questions from earlier in the session where the geometry remains undecided.

Physical fabricability is evaluated by comparing the geometry \RR{inferred from screenshots, without accessing the underlying CAD model,} against fabrication constraints. \RR{These constraints are specified as method-specific natural-language examples in the Gemini prompt (e.g., tool accessibility for deep, narrow slots in CNC milling).} \name{} flags features that risk fabrication failure under the selected process, such as wall thickness \RR{potentially} below 0.8 mm for FDM printing. \name{} also \old{}\RR{estimates} model dimensions \RR{using visible scale information, such as grid spacing or dimension annotations, and checks them} against machine working volumes, for example, a $220 \times 220 \times 250$ mm print bed, to identify geometry that exceeds build envelopes. Finally, \name{} reviews unresolved reflective questions and displays each retrieved question alongside the screenshot captured at its original timestamp, enabling users to view the exact context in which the question was initially raised.

Each concern card includes an on-demand ``Show me where and how to fix'' action. When the designer explicitly selects it, \name{} provides two forms of guidance. First, it generates a visual explanation that relates the fabrication concern to the affected geometry and illustrates a possible modification (Figure~\ref{fig:final_check}a). The explanation appears alongside the current CAD model so the designer can connect the guidance to the geometry they are editing. Second, \name{} identifies the active CAD application and provides tool-specific steps for making the modification (Figure~\ref{fig:final_check}b).

\subsection{Implementation}

The backend of \name{} is implemented in Python using FastAPI and communicates with the frontend via a WebSocket connection for real-time updates. The frontend is built in React and runs as a browser tab alongside the CAD application.

Screen capture uses the \texttt{mss} library. Each frame is downscaled to $640 \times 360$ pixels and JPEG-compressed at quality 50, keeping each image payload under 100\,KB. Frame differencing is computed with NumPy. Input monitoring uses \texttt{pynput} for global mouse and keyboard listeners. All AI calls (action classification, fabrication method detection, and question generation) use the Gemini API. Candidate questions are batched for delivery every 60 seconds, and observations older than 30 seconds are discarded before delivery. Explanation diagrams shown in the ``Tell me more'' view are generated by a separate image-generation model (gemini-2.5-flash-image).

\section{Technical Evaluation: \name{} works consistently across CAD environments}

To evaluate our claim that \name{} works across CAD environments, we evaluate its performance across five CAD tools which use different modeling paradigms. Beyond technical functionality across environments, we were curious how \name{}'s reflective questions may differ as the screenshots look different across environments, and whether they consistently identify the same themes. 

\begin{figure}[h]
\centering
\includegraphics[width=\linewidth]{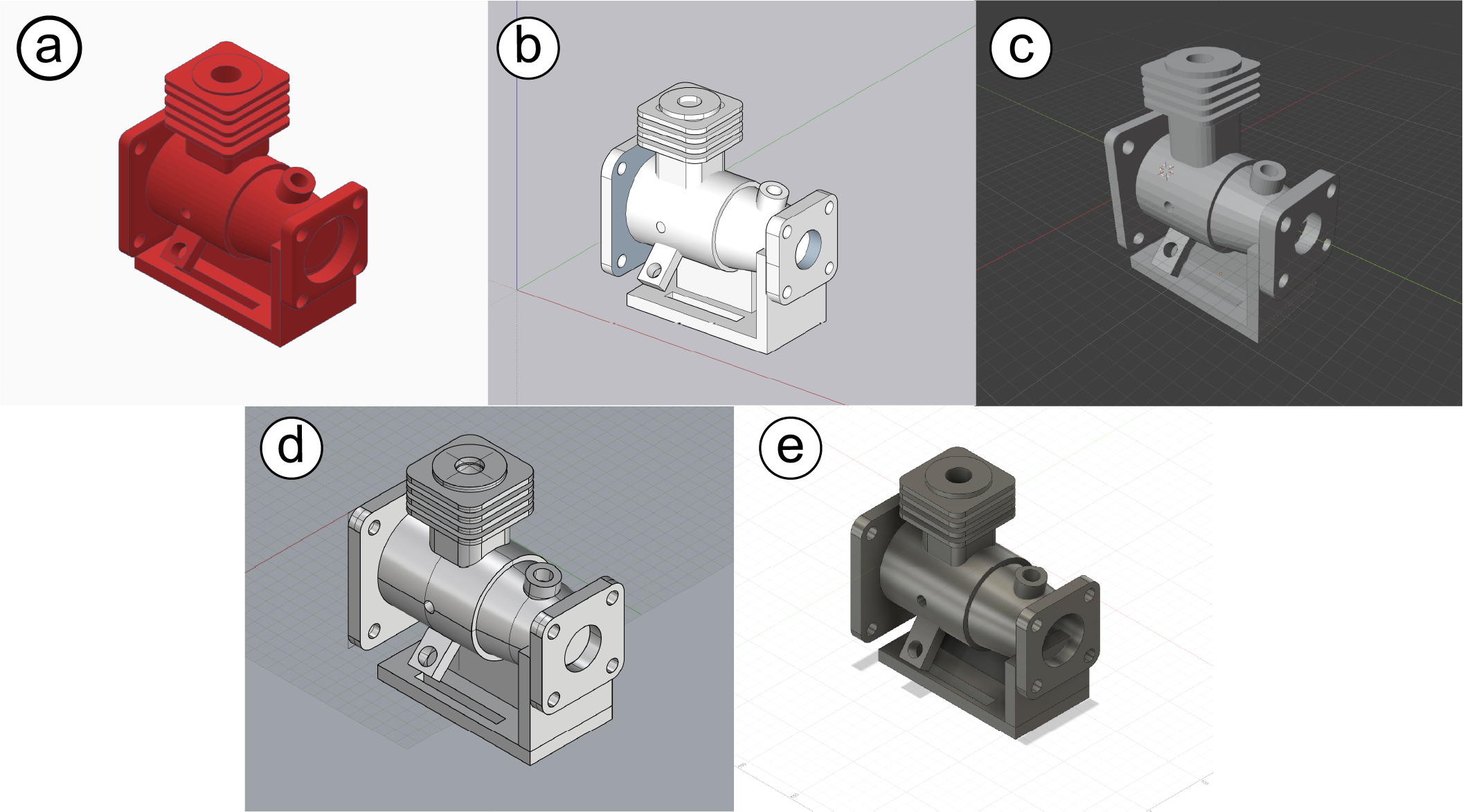}
\caption{The mechanical model reconstruction task across the five CAD environments. (a) Tinkercad; (b) SketchUp; (c) Blender; (d) Rhino; (e) Fusion 360.} 
\label{fig:cross-cad-task}
\end{figure}

We selected the following CAD environments: \textit{Autodesk Tinkercad} for constructive solid geometry, \textit{Trimble SketchUp 2026} for push-pull direct modeling, \textit{Blender 5.2} for mesh modeling, \textit{Rhinoceros 8} for curve and surface modeling, and \textit{Autodesk Fusion 360} for parametric feature history. We used the same mechanical model reconstruction task from~\citet{Deng_Chen_Olechowski_2024} in all five environments.  We selected this task because detailed features in the model introduce a range of geometric conditions, including thin and repeated structures, internal and angled geometry, holes, and interfaces between separate parts. Using a fixed target geometry also allowed us to observe how \name{} responded across CAD modeling paradigms (Results are shown in Figure~\ref{fig:cross-cad-task}). \RR{To reduce variations in personal modeling strategies we had} one evaluator reconstruct the same target geometry \RR{once} in each environment. \RR{In all five environments, \name{} relied solely on screenshots without accessing internal model geometry.} We used FDM 3D printing with PLA filament as the fabrication target in every session. We instrumented \name{} to record generated questions with their timestamp, triggering viewport screenshot, fabrication concern and decision category, the evaluator's response or rejection, and we manually conducted checks of whether the concern had been enacted in the model.

\begin{table*}[t]
\centering
\caption{Questions generated by \name{} per fabrication concern and CAD environment.} 
\label{tab_concern_matrix}
\footnotesize
\begin{tabular}{lccccccc}
\toprule
\textbf{Fabrication Concern} & \textbf{Tinkercad} & \textbf{Rhino} & \textbf{Blender} & \textbf{SketchUp} & \textbf{Fusion 360} & \textbf{Total} & \textbf{Env.} \\
\midrule
\multicolumn{8}{l}{\textbf{Design Intent}} \\
\hspace{2mm}Functional requirements (load, scale, use scenario) & 12 & 7 & 5 & 15 & 21 & 60 & 5/5 \\
\midrule
\multicolumn{8}{l}{\textbf{Material \& Structure}} \\
\hspace{2mm}Fastener-induced local failure & 2 & 6 & 14 & 21 & 19 & 62 & 5/5 \\
\hspace{2mm}Structural failure under load & 12 & 6 & 30 & 10 & 3 & 61 & 5/5 \\
\hspace{2mm}Wall / infill / structural geometry & 3 & 4 & 4 & 3 & 0 & 14 & 4/5 \\
\hspace{2mm}Material response to heat, pressure, and time & 0 & 8 & 0 & 1 & 0 & 9 & 2/5 \\
\hspace{2mm}Material choice & 2 & 1 & 3 & 1 & 2 & 9 & 5/5 \\
\hspace{2mm}\textit{Subtotal} & \textit{19} & \textit{25} & \textit{51} & \textit{36} & \textit{24} & \textit{155} & \\
\midrule
\multicolumn{8}{l}{\textbf{Assembly}} \\
\hspace{2mm}Tool access / assembly sequence & 17 & 22 & 18 & 39 & 11 & 107 & 5/5 \\
\hspace{2mm}Joining / retention / disassembly & 3 & 4 & 16 & 1 & 1 & 25 & 5/5 \\
\hspace{2mm}Fit / tolerance & 7 & 4 & 10 & 1 & 2 & 24 & 5/5 \\
\hspace{2mm}Component / hardware interference & 1 & 7 & 1 & 6 & 4 & 19 & 5/5 \\
\hspace{2mm}Thread / insert engagement & 5 & 3 & 2 & 0 & 7 & 17 & 4/5 \\
\hspace{2mm}\textit{Subtotal} & \textit{33} & \textit{40} & \textit{47} & \textit{47} & \textit{25} & \textit{192} & \\
\midrule
\multicolumn{8}{l}{\textbf{Process}} \\
\hspace{2mm}Internal support removal / cleanout & 0 & 9 & 0 & 0 & 0 & 9 & 1/5 \\
\hspace{2mm}Surface finish / post-processing & 1 & 2 & 1 & 2 & 2 & 8 & 5/5 \\
\hspace{2mm}Warping / bed adhesion / in-print stability & 1 & 0 & 1 & 2 & 2 & 6 & 4/5 \\
\hspace{2mm}Overhang / external support / bridging & 1 & 0 & 4 & 0 & 1 & 6 & 3/5 \\
\hspace{2mm}Print orientation & 1 & 1 & 1 & 1 & 1 & 5 & 5/5 \\
\hspace{2mm}Minimum printable feature & 1 & 0 & 0 & 0 & 0 & 1 & 1/5 \\
\hspace{2mm}\textit{Subtotal} & \textit{5} & \textit{12} & \textit{7} & \textit{5} & \textit{6} & \textit{35} & \\
\midrule
\textbf{Overall} & 69 & 84 & 110 & 103 & 76 & 442 & \\
\bottomrule
\end{tabular}
\end{table*}

\subsection{Question Distribution Across CAD Environments}

\begin{figure}[h]
\centering
\includegraphics[width=\linewidth]{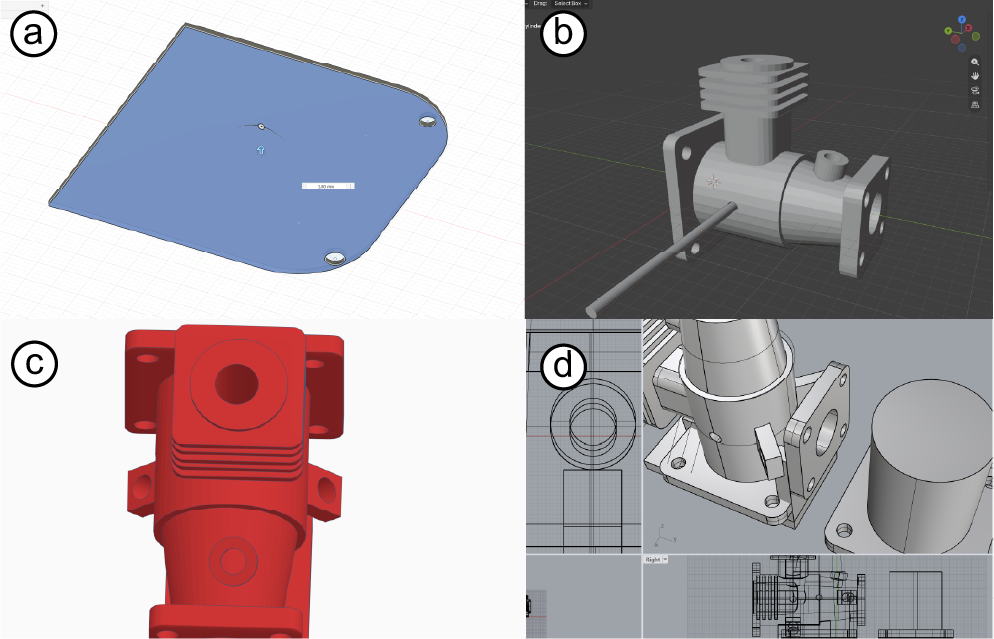}
\caption{Representative questions generated by \name{} across CAD environments. (a) In Fusion 360, \name{} asks whether a thin base with metal inserts is intended to be repeatedly unscrewed or remain assembled. (b) In Blender, \name{} asks whether a long rod may snap at its base when loaded from the end. (c) In Tinkercad, \name{} asks whether screws in the flange should pass through the plastic and be secured with nuts on the back. (d) In Rhino, \name{} asks whether making the entire gray block solid plastic would result in an excessively long print time.}
\label{fig:question_categories}
\end{figure}

\name{} generated 69 questions in Tinkercad, 84 in Rhino, 110 in Blender, 103 in SketchUp, and 76 in Fusion 360, yielding a total of 442 questions, grouped into four categories. \textit{Design Intent (DI)}: what the designer intends the object or feature to do (Figure~\ref{fig:question_categories}a). \textit{Material \& Structure (MS)}: material choice and the physical performance of the geometry (Figure~\ref{fig:question_categories}b). \textit{Assembly}:  how parts fit, connect, and remain accessible during assembly (Figure~\ref{fig:question_categories}c). \textit{Process}: how the geometry will be fabricated using the selected process (Figure~\ref{fig:question_categories}d).

Questions prompting the same fabrication decision were categorized under the same concern. This grouping produced 17 fabrication concerns across the four categories, as shown in Table~\ref{tab_concern_matrix}.

All five environments included questions from all four categories (Table~\ref{tab_concern_matrix}). Assembly and Material \& Structure together comprised 347 of the 442 questions (78.5\%). Across environments, \name{} generated the largest proportion of Material \& Structure questions in Blender (46.4\%), Assembly questions in Tinkercad (47.8\%), Design Intent questions in Fusion 360 (27.6\%), and Process questions in Rhino (14.3\%). Furthermore, \name{} raised 10 of the 17 fabrication concerns across all environments. These 10 shared concerns accounted for 380 of the 442 questions (86.0\%), ranging from 71.4\% of questions in Rhino to 94.2\% in SketchUp.

\begin{figure}[h]
\centering
\includegraphics[width=\linewidth]{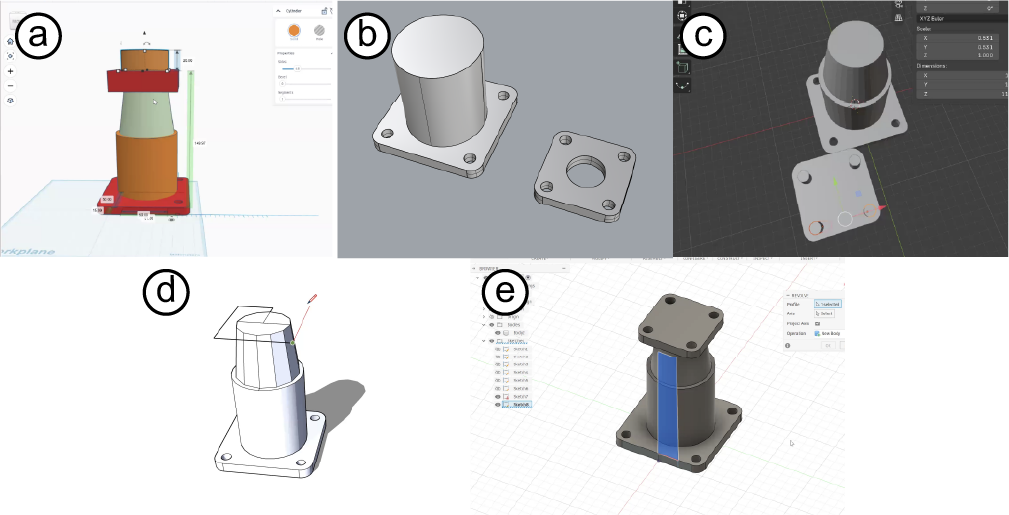}
\caption{Across five environments, \name{} asked whether a tall feature would snap off its base: (a) Tinkercad, (b) Rhino, (c) Blender, (d) SketchUp, (e) Fusion~360.}
\label{fig:snap_five}
\end{figure}

Despite differences in viewport visualization, \name{} consistently generated questions targeting these same core concerns. For example, in every environment, \name{} evaluated whether a tall geometric feature risked snapping off at its base (Figure~\ref{fig:snap_five}). In Tinkercad, \name{} asked \textit{``The tall tan pillar is built in flat layers. If it gets bumped from the side, should it snap off or stay rigid?''} (Figure~\ref{fig:snap_five}a). In Rhino, \name{} asked, \textit{``This middle part is tall. If someone pushes the top plate sideways, are you worried about it snapping off the base?''} (Figure~\ref{fig:snap_five}b). In Blender, \name{} asked \textit{``If the grey rod gets pushed from the end, are you worried about it snapping off at the base?''} (Figure~\ref{fig:snap_five}c). In SketchUp, \name{} asked, \textit{``The tall cylinder stands upright. If something pushes it from the side, will it need to resist snapping off where it meets the slab?''} (Figure~\ref{fig:snap_five}d). In Fusion~360 (Figure~\ref{fig:snap_five}e), \name{} asked \textit{``If you push on the top plate, will the grey neck be strong enough to keep from snapping off the base?''}

The recurrence of these concerns reflects the shared task and fabrication constraints across the five runs. Because each session reconstructed the same geometry for FDM printing with PLA, many of the same mechanical, assembly, and process considerations were relevant across environments. At the same time, differences in viewport representations altered which visual relationships were exposed during modeling, influencing how \name{} surfaced these shared concerns in each tool.

\subsection{Distinct Sources of Variation Across Environments}

Seven of the seventeen fabrication concerns appeared in fewer than five environments. These concerns were not evenly distributed across environments, with several concentrated within particular CAD tools. We therefore examined how differences in viewport representation and the interpretation of visible geometry contributed to this variation.

\begin{figure}[h]
\centering
\includegraphics[width=\linewidth]{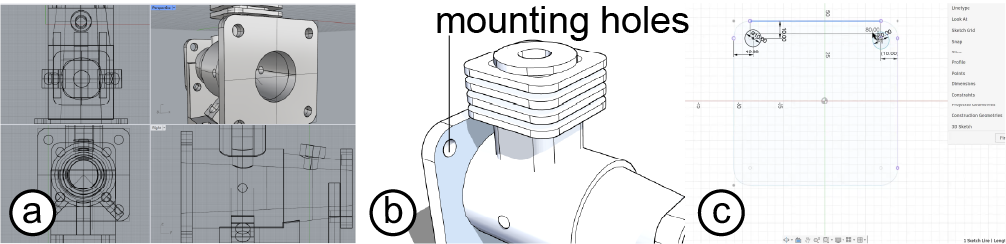}
\caption{What the viewport made visible. (a) Rhino's four simultaneous views kept the internal bore visible through wireframe and hidden-line display. (b) SketchUp kept the mounting holes visible alongside the central structure as the model developed. (c) Fusion 360's 2D sketching phase, before any 3D volume existed.}
\label{fig:viewport_visible}
\end{figure}

\textbf{What the Viewport Made Visible.} Rhino rendered the model in wireframe across four views, maintaining visibility of the internal tube through the outer geometry (Figure~\ref{fig:viewport_visible}a).  \name{} identified this geometry and asked \textit{``Looking at the central bore lines, how will you remove the temporary support plastic from inside that long, narrow tube?''} In the other four environments, the native viewports primarily exposed the model's external surfaces, and \name{} generated 0 internal support questions in those runs. This difference reflects the visual evidence available to \name{} during modeling: Rhino exposed the internal bore directly, while the other viewports foregrounded external geometry.

In SketchUp, the viewport repeatedly kept the mounting holes (Figure~\ref{fig:viewport_visible}b) and the expanding central structure visible together. This maintained their spatial relationship in view as new features were added, repeatedly surfacing questions about clearance and tool access. SketchUp generated 39 tool access questions in total. Fusion 360 transitioned from 2D sketching to 3D solid modeling, which shifted the focus of the questions. During the initial 2D sketching phase, \name{} inquired about scale and functional intent because 3D volumes were not yet present (Figure~\ref{fig:viewport_visible}c), for example, \textit{``Is the blue circle you just added meant to be a hole all the way through, or a solid peg sticking up?''} Once 3D features were introduced, the questions expanded to component roles and relationships within the assembly. Across the full run, Fusion 360 generated 21 Design Intent questions, the highest number among the five environments.

\textbf{How Similar Geometry Led to Different Questions.} The viewport alone, however, did not determine which fabrication concern \name{} raised. Similar cooling-fin geometry appeared across multiple environments, yet only Tinkercad generated a question coded as minimum printable feature. When the fin spacing became narrow, \name{} asked, \textit{``The gaps between these cooling fins are very narrow. Are they wide enough to print as separate features, or will the adjacent fins fuse together?''} Its generation rationale directly compared the visible gap with the printer nozzle width and considered whether the spacing could be preserved during printing.

Blender followed a different reasoning path around the same fin geometry. It initially treated the horizontal gaps as overhangs requiring support. Even when the gaps later became very tight, \name{} asked, \textit{``Since you're using supports, how will you scrape the extra plastic out after?''} Its generation rationale used the narrow spacing to reason about whether support material could be removed without damaging the fins. Thus, the same geometric condition led Tinkercad to consider print resolution, while Blender treated it as a consequence of an already established support strategy.

These cases show that cross-environment variation did not primarily change which broad fabrication concerns were relevant. Instead, differences in viewport representation and how visible geometry was interpreted shaped the focus of the questions.

\section{User Study: Guided Reflection Supports Fabrication Reasoning While Preserving Decision Ownership}

\old{} 

\RR{Our study aimed to understand how designers engaged with fabrication decisions when modeling directly with reflective questions from \name{} and when prompting Zookeeper to generate and revise geometry. We hypothesized that modeling with reflective AI support would encourage designers to engage more explicitly with fabrication considerations while maintaining greater ownership over design decisions than prompt-based geometry generation.}

\RR{To examine this, we conducted a within-subjects study comparing \name{} with Zookeeper. We selected Zookeeper because it supports generation and iterative revision of editable parametric CAD models through natural-language prompts. For \name{}, we chose Tinkercad as the modeling environment because its accessible direct-modeling interface reduces learning demands. This allowed us to focus on how designers engaged with fabrication decisions rather than their proficiency with complex CAD operations.}

\subsection{Participants}

We recruited 12 participants (5f/7m) through lab mailing lists and flyers. The study was reviewed by Cornell University's Institutional Review Board and determined to be exempt (IRB0149619). Each participant received \$20 for 90 minutes of participation. Participants' CAD backgrounds are summarized in Table~\ref{tab:participants}.

\begin{table}[h]
\centering
\caption{Participants’ backgrounds and relevant experience.}
\label{tab:participants}
\small
\begin{tabular}{p{0.2cm} p{0.5cm} p{1.1cm} p{2.5cm} p{3.0cm}}
\toprule
ID & Age & Background & CAD Tools & Experience \& Projects \\
\midrule
P1 & 25–34 & CS & Blender & 2-4y; teach fabrication \\
P2 & 18–24 & CS & Tinkercad,AutoCAD & <6m; PCB engineering \\
P3 & 18–24 & ME & three or more & 4+y; robotics + 3D printing \\
P4 & 18–24 & Design & three or more & 4+y; architecture \\
P5 & 18–24 & Media art & Maya, Blender & 1-2y; digital art  \\
P6 & 25–34 & Info Sci & Tinkercad,AutoCAD & <6m; PCB engineering \\
P7 & 18–24 & ME & three or more & 2-4y; fabrication \\
P8 & 18–24 & Arts/Tech & three or more & 4+y; robotics \\
P9 & 35–44 & Media art & three or more & 4+y; teach fabrication \\
P10 & 25–34 & Education & Tinkercad,Fusion360 & 2-4y; 3D printing + CNC \\
P11 & 18–24 & CS & Fusion360 & <6m; robotics \\
P12 & 25–34 & Design & three or more & 4+y; architecture \\
\bottomrule
\end{tabular}
\end{table}

\subsection{Tasks}

Participants completed two design tasks: a desktop drawer and a phone stand, each based on a task brief describing the requirements. \old{} Participants were given a ruler. The phone stand requires participants to reason about support, stability, and how the object will hold a physical phone, while the drawer introduces fit, clearance, and assembly. We asked participants to create a design they would be comfortable fabricating and to verbalize their thought process using a think-aloud protocol. The complete task briefs provided to participants are included in Appendix~\ref{app:task-briefs}.

\subsection{Procedure}

After the demographic survey, participants received a brief on-boarding session. We walked participants through the Tinkercad controls they would use during the task. For \name{}, participants viewed screenshots of an example question card, its Quick Reply options, and the expanded content shown after selecting Tell~me~more. 

Each participant completed two design sessions, one under each condition in counter-balanced order across the two tasks. Sessions lasted up to 30 minutes. Figure~\ref{fig:study-conditions} illustrates both conditions:

\begin{figure}[h]
    \centering
    \includegraphics[width=\linewidth]{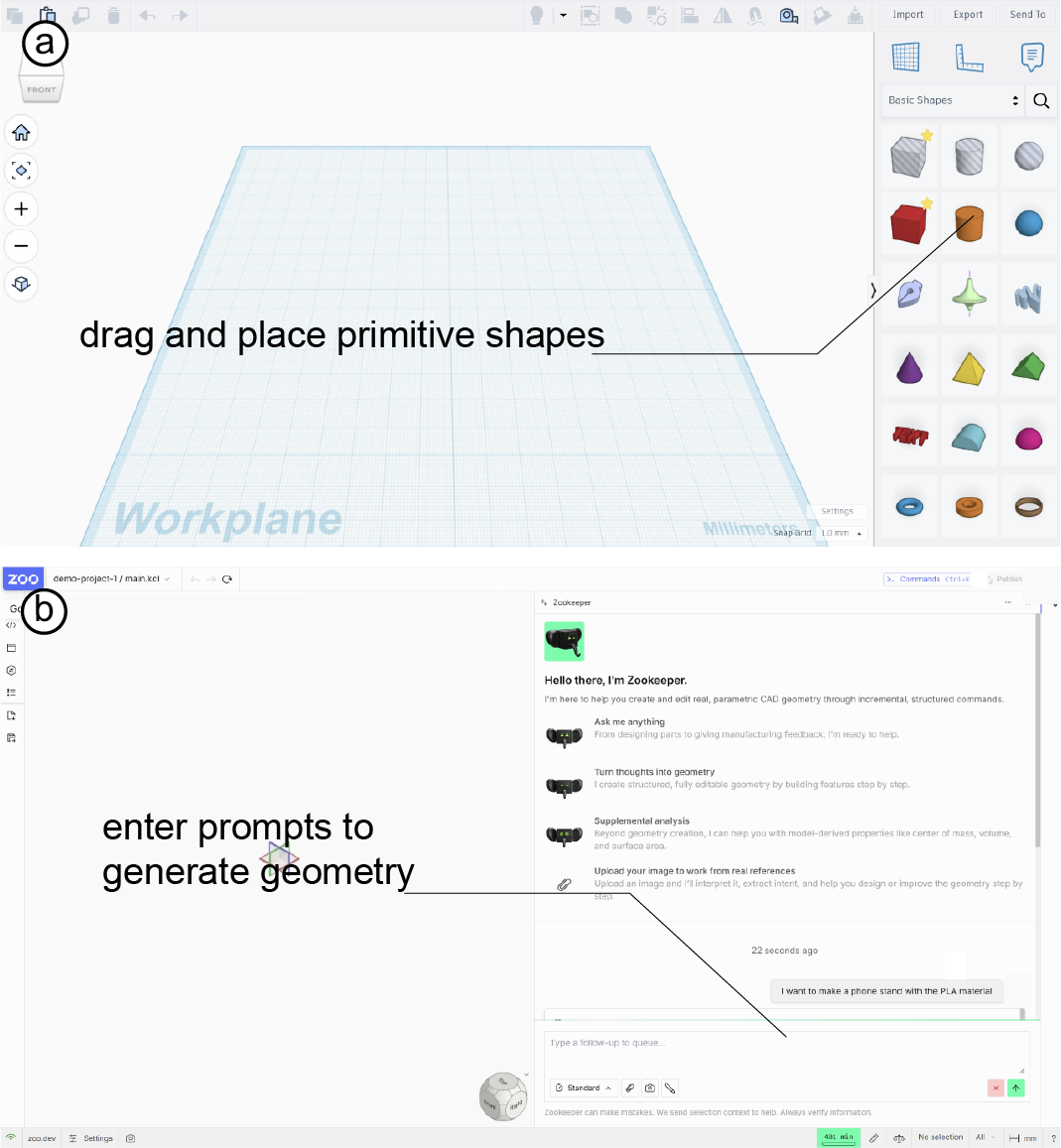}
    \caption{The two study conditions and how participants began each design task. (a) In the \name{} condition. (b) In the baseline condition.}
    \label{fig:study-conditions}
\end{figure}

\begin{itemize}

\item \textbf{\name{}}: participants constructed and modified the geometry directly in Tinkercad while \name{} ran alongside it and surfaced reflective questions during modeling. \RR{All participants used \name{}'s novice mode to maintain a consistent configuration.}

\item \textbf{Zookeeper\footnote{\url{https://zoo.dev/research/zookeeper}}}: participants described their intended design through prompts, used Zookeeper to generate the geometry, and iteratively revised the model through prompts.

\end{itemize}

After each task, participants completed a survey. After both tasks, we conducted a semi-structured interview to compare how participants reasoned, exercised design control, and understood the implications of their decisions across the two conditions.

We fabricated the designs from both conditions and invited participants back for a short interview. We used this interview to examine what participants noticed after handling the artifact and whether the physical outcome changed how they understood prior decisions.

\subsection{Metrics}
We collect 5 types of measurements during this study. 

\begin{figure*}[t]
\centering
\includegraphics[width=0.75\linewidth]{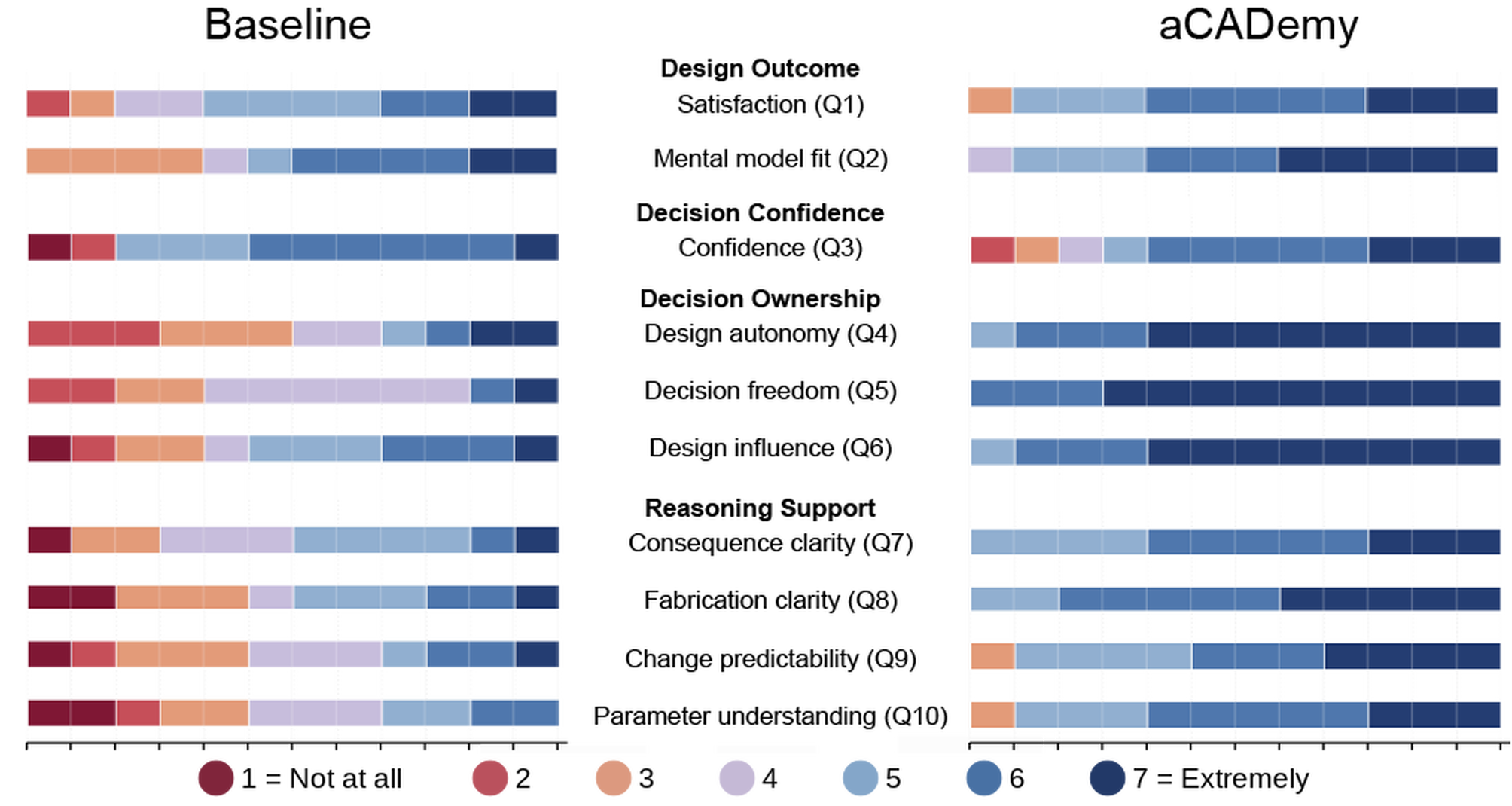}
\caption{Survey responses across ten post-task questions. Find the full survey in Appendix~\ref{app:survey}.}
\label{fig:survey-results}
\end{figure*}

\textbf{Post-task survey.}
To evaluate participants' experience, we conduct a post-task survey after each completed task. The survey comprises 7-point Likert scales measuring the following aspects: \textit{Design Outcome} (2 items), \textit{Decision Confidence} (1 item), \textit{Decision Ownership} (3 items, adapted from the Perceived Choice sub-scale of the Intrinsic Motivation Inventory~\cite{Ryan_1982}, reworded to refer to participants' control over how the design developed), and \textit{Reasoning Support} (4 items). We also include five open-ended questions about participants' design decisions, factors influencing those decisions, tool influence, uncertainty during design, and newly recognized fabrication constraints. See Appendix~\ref{app:survey} for the full list of questions.

\textbf{Engagement with reflective questions in \name{}.}
To study how participants reflect on and respond to the questions \name{} surfaces, we instrument \name{} to log each reflective question shown during the session. Logs contain the question, when it appeared and left the panel, and any interface response  by participants. We recorded whether participants answered through a \textit{Quick Reply}, deferred it using \textit{Not Now}, rejected it as \textit{Not Applicable}, or left it unanswered. We reviewed subsequent modeling to determine whether the question led to a corresponding edit.

\textbf{Design reflections and interviews.} 
To understand how \name{} impacts participants' design decisions and reflection on the process, we measure reflection during task execution, after each individual task, and after the entire experiment. During tasks we use a think-aloud protocol to capture in-situ reflection and hesitations that are apparent in the moment but lost in~hindsight.

After the study, we conducted a semi-structured interview. We asked participants to compare their experiences, how they made decisions, their sense of ownership, and their understanding of the implications of those decisions.

\textbf{Fabrication outcomes.} 
We evaluated the fabricated designs to examine whether participants' digital models could be fabricated as modeled and to identify any remaining issues. We recorded the fabrication method, whether researcher intervention was required before fabrication (to make it possible to fabricate) or during assembly, and the resulting physical outcome.  We inspected the fabricated objects for visible defects or deviations from the intended geometry.

\textbf{Post-fabrication reflection.}
We showed participants their fabricated designs and asked them to compare these with their expectations. We asked what fabrication issues they noticed, whether handling the artifact changed how they understood design decisions, and whether it changed how they interpreted reflections encountered during the task.

\subsection{Data Analysis}

We analyzed interaction logs, fabricated artifacts, think-aloud recordings, semi-structured interviews, and post-fabrication interviews.

\textbf{Interaction analysis.} We logged each question (including repeats). We studied the logs and CAD edits after each question. We categorize each combination of interface response with the subsequent modeling activity as \textit{Quick Reply only}, \textit{Quick Reply $\rightarrow$ Model change}, \textit{Not Now only}, \textit{Not Now $\rightarrow$ Model change}, \textit{Not Applicable}, \textit{Unanswered only}, and \textit{Unanswered~$\rightarrow$~Model~change}.

\textbf{Qualitative analysis.} We conducted thematic analysis of think-aloud recordings, post-task reflections, semi-structured interview transcripts, and post-fabrication interview transcripts to examine participants' reasoning and decision-making behaviors. Using a semantic approach, we performed open coding to identify initial codes. We refined, merged, and reorganized these codes through two rounds of analysis. In the first round, we consolidated semantically similar codes into higher-level concepts. In the second round, we grouped these concepts into broader thematic categories related to constraint awareness, trade-off reasoning, decision ownership, responses to the fabricated results, and cross-condition differences.

\subsection{Results}
We organize our results into four parts: survey responses; engagement with reflective questions; design reflections and interviews; and design and fabrication outcomes.

\subsubsection{Survey Responses: \name{} enhances reasoning support and decision ownership, and users are more satisfied with the results. \old{}}

Figure~\ref{fig:survey-results} provides an overview of participants’ post-task survey responses. For \textit{Design Outcome} (Q1--Q2), 11 of 12 participants rated their satisfaction with the final design (Q1) \old{}\RR{positively} (5--7) in the \name{} condition, compared with 8 of 12 in the baseline condition. For how well the final object represented what participants had initially envisioned (Q2), 11 of 12 rated 5--7 with \name{}, compared with 7 of 12 in the baseline condition, \old{}\RR{where 4 participants rated this item negatively}. \textit{Decision Confidence} (Q3) was similar across conditions.

For \textit{Decision Ownership} (Q4--Q6), all 12 participants rated all three items at 5--7 in the \name{} condition. These numbers are much lower in the baseline condition: (Q4)~autonomy over how the design developed was rated positively by 4/12, (Q5)~freedom to make design decisions by 2/12, and (Q6)~influence over the design process by 7/12.

\textit{Reasoning Support} (Q7--Q10) showed clear differences between conditions. All 12 participants rated the clarity of design consequences (Q7) and fabrication implications (Q8) positively with \name{}, compared with 6 of 12 in the baseline condition for each item. For predicting the effects of a design change (Q9) and understanding relationships between design parameters (Q10), 11 of 12 participants rated 5--7 with \name{}, compared with 4 of 12 in the baseline condition for each item. We contextualize these findings with empirical observations from other analyses.

\begin{figure}[htbp]
\centering
\includegraphics[width=\linewidth]{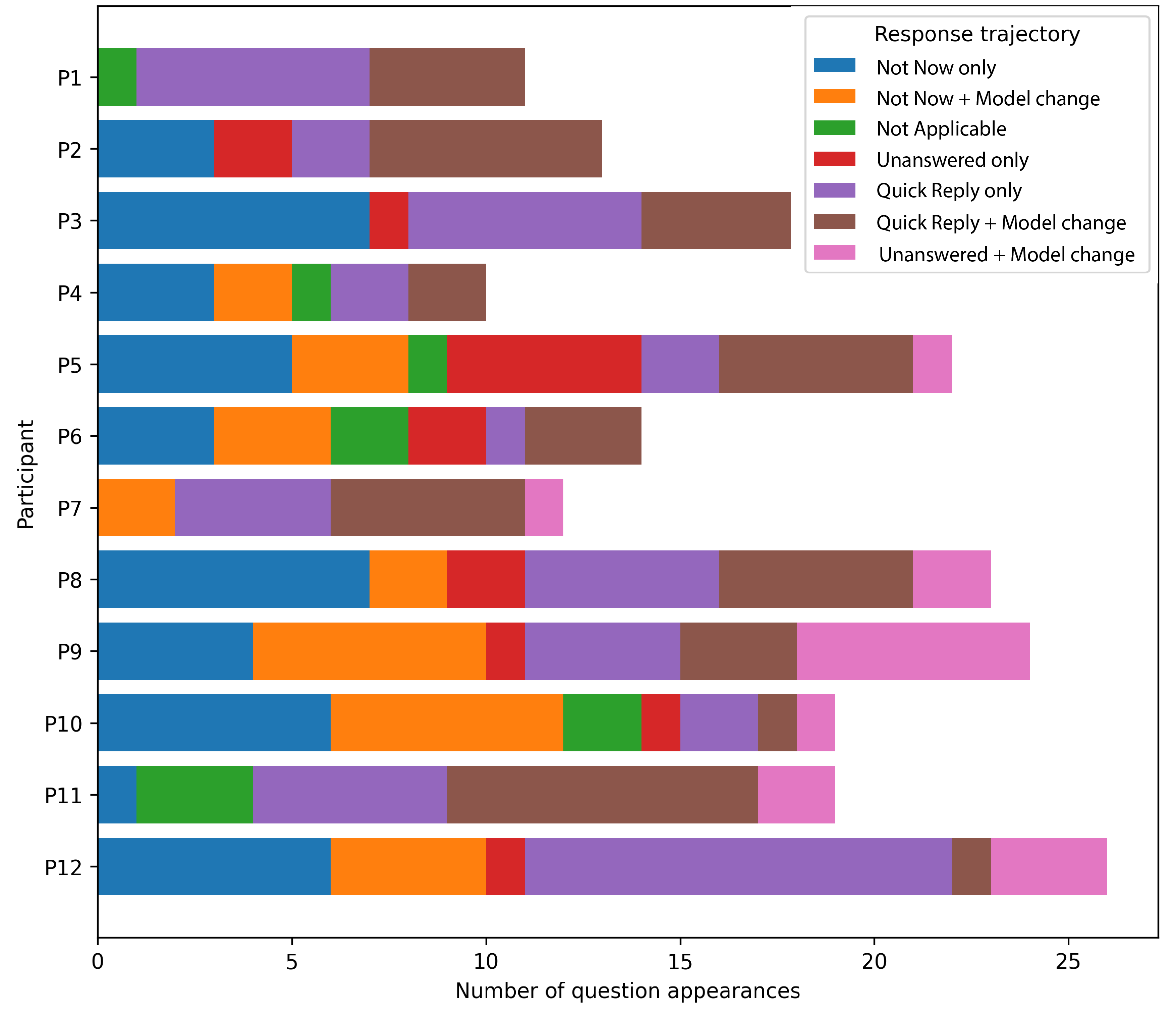}
\caption{Distribution of reflective-question response trajectories across participants. Each horizontal bar represents all question appearances encountered by one participant, partitioned into mutually exclusive response trajectories.}
\label{fig:question_response_distribution}
\end{figure}

\subsubsection{Engagement with Reflective Questions Did Not Necessarily Lead to Immediate Action}

Across the 12 \name{} sessions, \name{} surfaced 211 reflective questions. Figure~\ref{fig:question_response_distribution} summarizes the distribution of response trajectories for each participant.

\begin{figure*}[t]
\centering
\includegraphics[width=\linewidth]{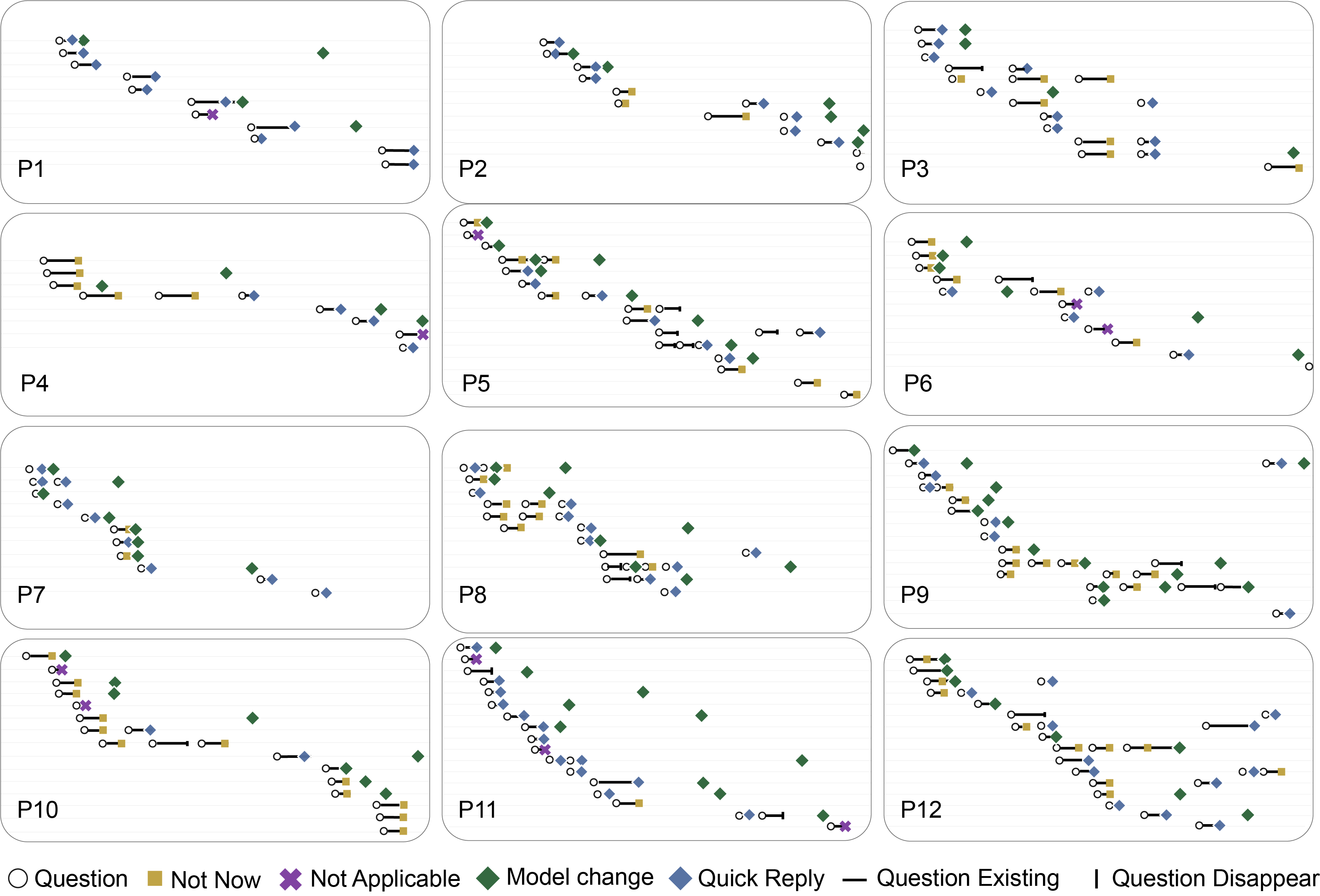}
\caption{Question appearances and participant responses across normalized session duration. Each panel represents one participant, and each row represents one distinct reflective question. Circles mark question appearances. The solid segment following each circle indicates how long the question remained visible in the active panel, ending when the participant responded or when the question left the panel. Squares indicate Not Now, crosses indicate Not Applicable, blue diamonds indicate Quick Reply, and green diamonds indicate a subsequent model change identified from the screen recording.}
\label{fig:question_response}
\end{figure*}

Participants selected a \textit{Quick Reply} in 97 question appearances, including 47 that were followed by a corresponding model change. They selected \textit{Not Now} in 73 appearances, including 28 that were later followed by a model change. Sixteen additional question appearances were left unanswered but were later followed by a corresponding model change. Participants marked 10 appearances as \textit{Not Applicable}, while 15 were left unanswered and were not followed by a corresponding model change.

To understand how these interaction patterns unfolded during participants' design processes, we reviewed the corresponding screen recordings and think-aloud recordings and identified three patterns: (1)~questions reinforced fabrication reasoning participants had already formed, (2)~questions became actionable as the model developed further, and (3)~participants engaged with questions without making a corresponding model change.

\textbf{\textit{Reflective questions reinforced participants' existing fabrication reasoning (P1, P3, P7, P8, P9).}}
The surfaced questions intersected with fabrication considerations already present in their reasoning. P1 responded to 10 of 11 question appearances through a \textit{Quick Reply}, four of which were followed by a corresponding edit (Figure~\ref{fig:question_response}, P1). P1 had designed the phone stand specifically to eliminate support structures and noted that they understood the relevant constraints when flagged by \name{}. P7 had similarly considered the clearance between the inner drawer and enclosure before \name{} surfaced a question about their fit. Before this question appeared, P7 resized the inner drawer to create clearance, stating, \textit{``I'm gonna make it slightly smaller, so we have a nice tolerance to fit in there.''}

\old{}\RR{P3, P8, and P9 described the questions as reminders during modeling.} P3 described them as \textit{``helpful reminders at times''} for familiar 3D-printing rules, while P8 stated that they \textit{``reminded me of a few things that I had left out previously,''} including structural strength. \old{}
\RR{These questions reinforced existing considerations and brought overlooked concerns back to their attention.}
\RR{When questions were repeated, P8 found them distracting. P9 found reminders about wall thickness useful but wanted \name{} to skip questions about fabrication considerations they had already thought through.}

\textbf{\textit{Deferring fabrication decisions supported later action (P4, P5, P6, P10, P12).}} 
\name{} surfaced fabrication decisions before participants were ready to resolve them. 

P4 and P12 used \name{}'s questions to decide on fabrication methods. P4 established the target dimensions and angles. When \name{} later asked how the phone stand would be fabricated, P4 selected 3D printing. P12 similarly began with a drawer and joined panels without a predetermined fabrication method. After \name{} surfaced sheet-based options, P12 selected laser cutting with wood, describing this question as \textit{``a fundamental part''} of establishing the fabrication direction. P5's fabrication choice changed through interaction with \name{}. P5 initially considered laser cutting, but after \name{} explained this requires planar parts, P5 shifted toward 3D printing to accommodate non-planar geometry. Later, when \name{} pointed out that using equal nominal dimensions could cause the printed parts to fit too tightly, P5 stated, \textit{``I just recognize I need to give some space,''} and reduced the lid width to create clearance.

P6 and P10 interacted with the same questions differently by postponing decisions until more of the geometry was established. When an early material-property question faded, P6 stated, \textit{``I would have wished it stayed a bit longer, because I was taking the time to think.''} When \name{} later resurfaced a related question, P6 acted on this consideration. P10 similarly selected \textit{Not Now} when \name{} asked whether an initial solid wedge would be 3D printed or CNC machined (Figure~\ref{fig:question_response}, P10), stating, \textit{``Not sure for now, because I want to finish this.''} P10 later explained that they needed the geometry to develop before deciding.

\textbf{\textit{Engaging with a surfaced question did not necessarily lead to a model change (P2, P11).}} 
P2 struggled to translate an unfamiliar fabrication concern into an actionable decision. When \name{} surfaced a question about unsupported floating geometry, P2 stated, \textit{``I really don't get what it means.''} After opening the detailed explanation, P2 still stated, \textit{``I can't apply it right,''} and left the geometry unchanged (Figure~\ref{fig:question_response}, P2). During the post-fabrication interview, P2 explained that if \name{} had marked the concern as a \textit{``top priority,''} they \textit{``maybe ... would have addressed it more.''}

P11 followed a different trajectory. P11 understood that the spherical handle would require support and reviewed \name{}'s visual explanation before deciding to retain the geometry. P11 later explained, \textit{``because I saw it work on the question in the image, I thought we should stick with it.''} In this case, the question was understood, but the explanation increased P11's confidence in their design.

\subsubsection{Design Reflections and Interviews}

Our thematic analyses revealed two main observations: how the tools shaped the development of participants' designs and how participants exercised control over the design process.

\textit{\textbf{How reflection and generation shaped design development.} } 
The two conditions of using AI supported participants in developing ideas in different ways.

Zookeeper generated geometry which served as a reference for subsequent decisions. P8 left the placement of the drawer rails unspecified, and later retained the generated rails, explaining that \textit{``it changed how I imagined the rails from the bottom to the sides.''} At the same time, participants encountered these generated choices before understanding the reasoning. P8 stated, \textit{``I don't really know the choices it made''} because \textit{``it didn't explain that process.''} P12 showed a different trajectory. The generated phone stand differed from what they imagined. Rather than re-prompting, P12 continued from the generated result, describing themselves as \textit{``trying to counsel myself and to follow the AI generated model and to make some modifications.''} In these cases, participants built on generated content.
 
In \name{}, design direction changed through the considerations surfaced around participants' own geometry. P11 began with a simple idea of an outer box and an inner drawer, but questions about fit, wall thickness, finish, and access made them re-imagine how to do this. P11 explained that the questions \textit{``got me thinking more out there''} and \textit{``elaborated on my thinking.''} P5 similarly highlighted the value of seeing alternatives during this process, explaining that \textit{``if I choose the A, but I also learn about the B and C.''} P4 described this difference as the baseline having \textit{``no middle step,''} whereas \name{} made it clearer \textit{``what kind of problem you're gonna face and how to solve it.''}

In these examples, GenAI influenced design by presenting geometry that participants could interpret and continue modifying, while \name{} influenced design by introducing considerations and alternatives around their existing geometry.

%

\textit{\textbf{How participants exercised design control.} } In the baseline condition, participants communicated their intended changes \textit{to AI}. P10, for example, described the generated drawer as a \textit{``starting point''}. Local revisions required participants to communicate the intended change back by iteratively modifying the prompt. P12 identified the generated back wall as too thick but struggled to refer to the specific part in the prompt. P7 also repeatedly tried to find the right language to change their prompt. As P7 recalled, \textit{``when I tried to remove the problem, it kind of made everything even worse, so I told the AI to just forget everything, go back a step.''}

\begin{table*}[t]
\centering
\caption{Fabrication and physical outcomes across all 24 artifacts. 3DP indicates 3D printing, and LC indicates laser-cut. The asterisk ($^*$) denotes that the participant did not specify a fabrication method during modeling and 3DP was used as the study protocol default. The dagger ($\dagger$) indicates researcher intervention before fabrication or during assembly.}
\label{tab:fabrication_detailed_outcomes}
\small
\renewcommand{\arraystretch}{1.25}
\setlength{\tabcolsep}{5pt}
\begin{tabularx}{\textwidth}{
    @{}    l    l    l    >{\raggedright\arraybackslash}X    l    l    >{\raggedright\arraybackslash}X    @{}
}
\toprule
\multirow{2}{*}{\textbf{ID}} &
\multicolumn{3}{c}{\textbf{aCADemy Condition}} &
\multicolumn{3}{c}{\textbf{Baseline Condition}} \\
\cmidrule(lr){2-4}
\cmidrule(lr){5-7}
&
\textbf{Method} &
\textbf{Task} &
\textbf{Physical Outcome} &
\textbf{Method} &
\textbf{Task} &
\textbf{Physical Outcome} \\
\midrule
P1 & 3DP & Phone stand & \textbf{Success} &
3DP & Drawer & \textbf{Success} \\
P2 & 3DP & Drawer & \textbf{Fit \& Assembly}&
3DP & Phone stand & \textbf{Print \& Surface} \\
P3 & 3DP & Phone stand & \textbf{Success} &
3DP$^*$ & Drawer & \textbf{Fit \& Assembly}\\
P4 & 3DP & Phone stand & \textbf{Success} &
3DP$^*$ & Drawer & \textbf{Success} \\
P5 & 3DP & Drawer & \textbf{Success} &
3DP & Phone stand & \textbf{Success} \\
P6 & 3DP & Phone stand & \textbf{Success} &
LC$^\dagger$ & Drawer & \textbf{Fit \& Assembly}\\
P7 & 3DP & Drawer & \textbf{Success} &
3DP & Phone stand & \textbf{Success} \\
P8 & 3DP & Phone stand & \textbf{Success} &
3DP$^*$ & Drawer & \textbf{Fit \& Assembly}\\
P9 & 3DP & Drawer & \textbf{Success} &
3DP$^\dagger$ & Phone stand & \textbf{Geometry \& Stability}\\
P10 & 3DP & Phone stand & \textbf{Success} &
3DP & Drawer & \textbf{Success} \\
P11 & 3DP & Drawer & \textbf{Print \& Surface}&
3DP & Phone stand & \textbf{Geometry \& Stability}\\
P12 & LC & Drawer & \textbf{Success} &
3DP & Phone stand & \textbf{Success} \\
\bottomrule
\end{tabularx}
\end{table*}

When using \name{}, participants continued to construct and modify the geometry directly while reflective questions introduced fabrication considerations during modeling. Participants (P1, P3, P4, P5, P7, P8, P9, P12) associated this with greater control over the design. P3 stated \textit{``you still maintain all control, really,''} juxtaposing that against the baseline, where \textit{``you obviously have less control.''} P5 similarly described the Baseline model as \textit{``generated by the AI, not by me''} and stated, \textit{``I lose my control,''} whereas in \name{}, \textit{``the choices is still in my hand. I can do the decision.''} In contrast, P2 reported \textit{``full control''} in both conditions.

\subsubsection{Design and Fabrication Outcomes}

\begin{figure}[h]
\centering
\includegraphics[width=\linewidth]{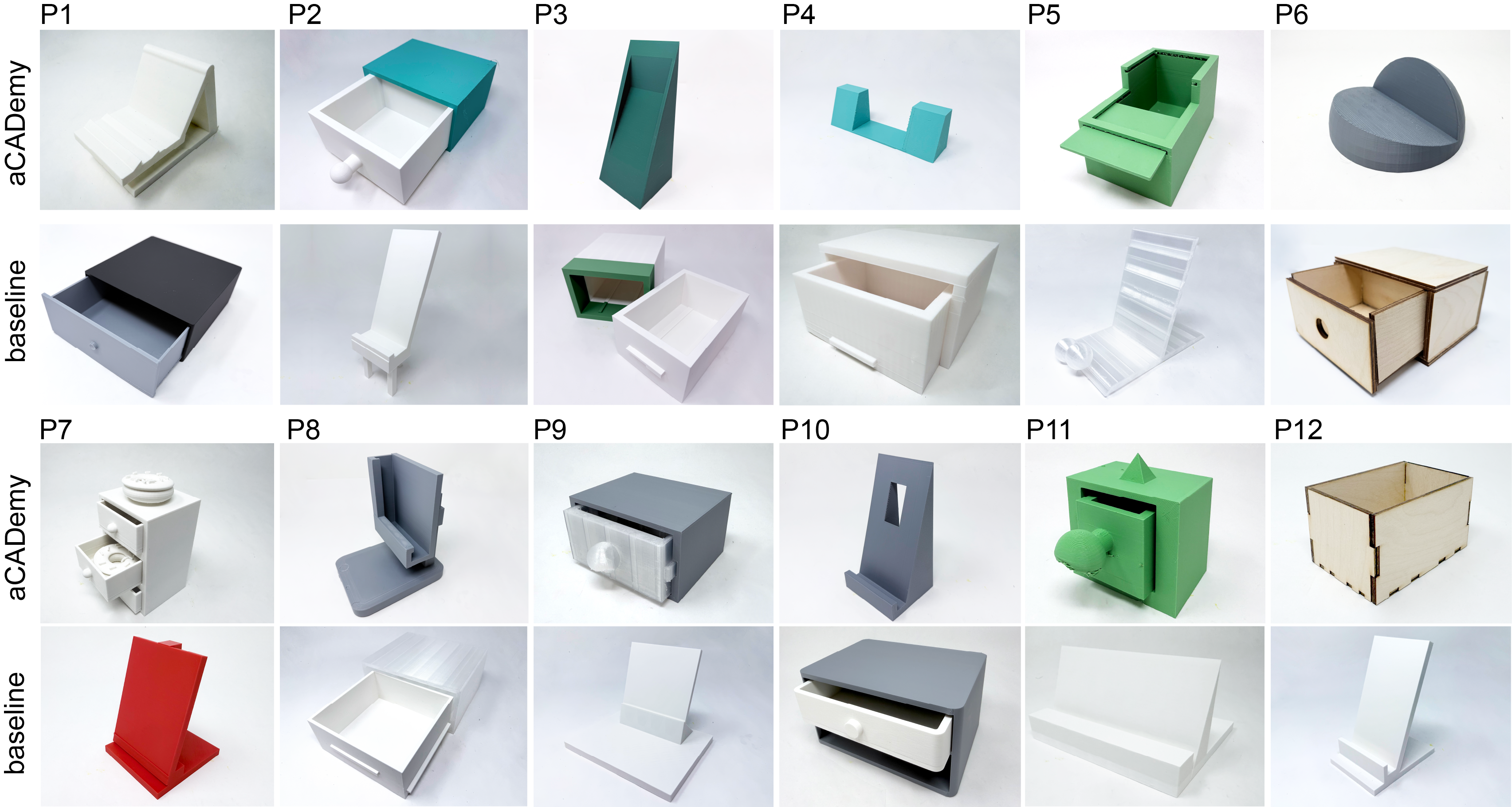}
\caption{The 24 physical artifacts fabricated from participants' final designs across the two study conditions, including 12 phone stands and 12 desktop drawers.}
\label{fig:participant-designs}
\end{figure}

We fabricated all designs, 22 through 3D printing and two through laser cutting. Figure~\ref{fig:participant-designs} shows the resulting artifacts. We followed participants' fabrication choices and used 3D printing as the default. Table~\ref{tab:fabrication_detailed_outcomes} summarizes each artifact's fabrication method and physical outcome.

\begin{figure}[h]
\centering
\includegraphics[width=\linewidth]{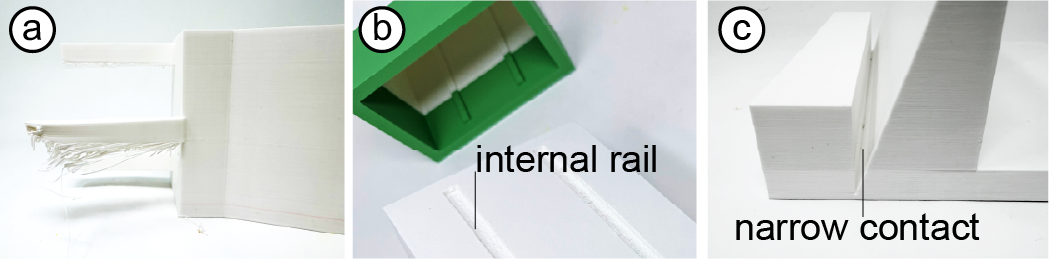}
\caption{Representative physical fabrication variations across conditions. (a) P2's GenAI phone stand experienced strand collapse when support structures under misaligned legs became unstable during printing. (b) P3's GenAI drawer featured an internal rail that terminated midway rather than extending through the interior, preventing the inner box from sliding in. (c) P11's GenAI phone stand formed a narrow contact area that produced a fragile connection.}
\label{fig:fabrication_artifacts}
\end{figure}

\textit{\textbf{Physical inspection and failure modes.}}
16 artifacts were fabricated successfully, while eight (6 baseline condition, 2 in \name{}) exhibited physical issues summarized in Table~\ref{tab:fabrication_detailed_outcomes}. Three 3D-printed drawer artifacts (P2, P3, P8) exhibited fit or assembly issues. For P2 and P8, tight clearances generated sliding friction, whereas P3's Baseline drawer featured an internal rail that terminated midway through the cavity, mechanically blocking the inner box from sliding in (Figure~\ref{fig:fabrication_artifacts}b). Overhangs and support structures  affected the printed results. Tall supports under the misaligned legs of P2's Baseline phone stand became unstable during printing, producing spaghetti-like strands (Figure~\ref{fig:fabrication_artifacts}a). For P11's \name{} drawer, support removal left an irregular surface beneath the handle, while P11's Baseline phone stand formed a narrow contact area at the base that yielded a fragile connection (Figure~\ref{fig:fabrication_artifacts}c). Two models required interventions: we manually glued P6's Baseline drawer because the design omitted interlocking joints, and we removed floating disconnected components from P9's Baseline phone stand before printing. In the baseline condition, three designs did not include an explicit fabrication method, so we defaulted to 3D printing. In contrast, all designs in the \name{} condition included an explicit method and were fabricated without intervention. This pattern suggests that participants more consistently carried fabrication decisions through to a concrete fabrication plan when using \name{}.

\textbf{\textit{Fabrication choices varied across the drawer designs.}}
All phone stands were 3D printed, whereas the drawer task resulted in varied fabrication choices. Seven participants explicitly selected 3D printing, two selected laser cutting, and three did not specify a fabrication method and were therefore 3D printed. We examined how participants arrived at different fabrication choices for the same drawer task.

P2 3D printed because they felt that a plastic enclosure was more suitable for small desktop storage. P2 first ruled out laser-cut wood, stating, \textit{``I don't want this to be laser-cut wood,''} and then noted that the small enclosure \textit{``could be plastic.''} Based on this decision, P2 decided, \textit{``I think we're gonna be 3D printing this.''} P5 initially considered laser cutting, but moved toward 3D printing as the design developed into a three-dimensional enclosure that they wanted to fabricate as a single form. P7, P9, and P11 chose 3D printing to avoid assembling multiple laser-cut parts. P11 described this additional assembly as \textit{``too much of a hassle.''} After developing interlocking joints, P12 chose laser cutting with wood. Thus, even within the same drawer task, participants arrived at different fabrication methods depending on the form they had developed. Although these choices differed, participants explicitly articulated the reasoning behind their fabrication decisions. It points to explicit agency of participants without \name{} prescribing a fabrication method.

%

%

%

\textbf{\textit{Physical fabrication changed the basis of participants' design evaluations.}} For three participants (P2, P7, P11), physical outcomes changed how they interpreted fabrication questions that had been surfaced during modeling. P2 had struggled to understand the earlier question about floating geometry. After seeing the resulting print issue, P2 connected the question to the physical failure and reflected that they had not understood \textit{``what the consequences were going to be.''} P7 similarly reconsidered an earlier fit question after assembling the fabricated drawer. Although the side clearances \textit{``fit really nicely,''} the drawer still could not close  because of insufficient clearance at the back. In contrast, P3 reported that the fabricated results were largely consistent with what they had expected, leaving their earlier judgments substantially unchanged. These cases show that reflective questions continued to shape participants' reasoning beyond the modeling session: once the physical consequences became observable, participants returned to concerns surfaced earlier and reconsidered what those questions meant for their designs.

%

%

%

%

%

%

%

%

%

%

%

%

%

%

%

%

%

%

%

%
%

%

%

%

%

%

%

%
%

%
%

\section{Discussion}

Our findings highlight three implications for designing reflective AI support in CAD. \old{}

\subsection{Reflection as a Different Role for AI in CAD}

Our findings revealed two perspectives on the role of AI for CAD: how it can be used to scaffold emerging intent (while preserving user agency) and how to interpret confidence in the context of interacting with AI assisted design.

\textit{\textbf{Scaffolding emerging intent.}} 
\name{} helps designers externalize their emerging intent into design decisions. Importantly, participants experienced these decisions \textit{as their own} rather than as suggestions handed to them. Our findings suggest a role for AI in CAD that supports reasoning while designers continue to develop the model. Prior work has explored related forms of AI support in different domains, including decision support through question-based explanations~\cite{danry2023askme}, everyday task assistance through intent-grounded interaction~\cite{Cho_2025}, and digital design through in-action reflective prompting~\cite{Xu_Jamplate_2024}. Our findings extend this to CAD, where intent develops together with an evolving geometric model and where geometric decisions carry fabrication consequences. Prior work has also shown that iterative prompting can be difficult for non-expert users~\cite{Zamfirescu_2023}. In our study, this difficulty appeared when participants wanted to revise specific parts of geometry. Users often lack the language to describe mechanical parts~\cite{kwatra_splatoverflow_2024}. Prompt-based generation requires designers to express intended changes through language and then interpret those changes in the generated model. Iterations may also inadvertently override decisions in the model that already matched the designer's intent. \citet{Unceta_Subías-Beltrán_Pujol_2026} describe a related gap as \textit{epistemic debt}, where generated output is used before its underlying reasoning has been reconstructed and interrogated. By taking a design-first approach, \name{} keeps the user working in one modality: the CAD model, reducing the need to rely on language as an intermittent modality, in line with the notion of design alignment~\cite{Casey_Willis_2025}. \RR{This difference in modeling modality may have contributed to participants' sense of decision ownership, as they directly modified geometry in Tinkercad rather than instructing AI to do so.}

\textbf{\textit{Interpreting confidence in AI-assisted design.}} 
Prior work on AI-assisted decision making has shown that self-confidence shapes reliance on AI and that confidence grounded in appropriate evidence supports more effective human-AI decision making~\cite{Chong_2022,Ma_2024}. Designers' confidence in themselves and in AI has been shown to evolve through interaction, impacting their likelihood of accepting AI suggestions~\cite{Chong_2023}. Our findings build on this work by showing that, in CAD, \old{}\RR{similar reported decision confidence can accompany different levels of perceived decision ownership.} Confidence alone does not indicate how designers arrived at that confidence or how well they understood the decisions embodied in a model. Fabrication provides an opportunity to reassess that; physical outcomes reveal hidden consequences during modeling which cause designers to reinterpret decisions. AI-supported CAD should therefore not aim simply to increase designers' confidence. It should help designers ground their confidence in the reasoning behind geometric decisions and revise that confidence as new evidence impacts their original intention.

\subsection{Reflection Does Not Need an Immediate Response}
Reflective questions did not always lead to an immediate response. Of the 73 question appearances marked \textit{Not Now}, 28 were later followed by a corresponding model change. Deferring a question does not necessarily mean that the question was irrelevant. It can indicate that a fabrication consideration became explicit before enough context was available to resolve it. For reflective AI, this raises the question of whether a useful interaction should always end with an answer. Allowing a question to remain unresolved gives designers room to consider alternatives before committing. AI support may therefore benefit from allowing unresolved considerations to remain open. Resolving a question prematurely reduces the opportunity to consider additional information before commitment. This also suggests that reducing friction in the interaction does not necessarily require accelerating every decision. \RR{Reflective AI could preserve unresolved considerations as the design evolves, allowing designers to revisit them when more context is available.}

\subsection{Knowing why versus knowing how}
We reveal a tension between recognizing concerns and being able to resolve them. \name{} helps designers notice relevant fabrication considerations to support informed decision making. \RR{Participants’ mixed reactions to reminders in novice mode reveal a distinction between knowing a fabrication principle and having considered its implications for a particular design. While novice and expert modes differentiate question depth based on designers' fabrication expertise, even experienced designers may benefit from fundamental questions when they have not yet considered their implications. Reflective AI could adapt its questions to both what designers know and their prior design considerations.}

\old{}
\RR{Once a fabrication concern is raised, designers need to understand why it matters and how it relates to their design.} Designers may still not know how to translate that understanding into a change in CAD. And a modeling change does not guarantee that the resulting artifact will work as intended after fabrication. We argue that AI support should prioritize helping designers understand why decisions matter, while leaving the choice of how those decisions are resolved to the designer. One way to support this understanding is to make relevant trade-offs explicit. Comparing different workflows or design alternatives is one possible approach, making the consequences and trade-offs behind different choices easier to examine~\cite{feng2026}. In this framing, alternatives are not prescriptions for how to proceed, but help designers understand their options. Prioritizing \textit{why} preserves designers' agency by keeping them responsible for how consequential fabrication decisions are resolved\old{}.

\section{Limitations and Future Work}

\RR{\textbf{Observing Geometry Across CAD Environments.} We chose screenshot-based observation to support \name{} across CAD environments. This approach limits geometric understanding to what is visible in the viewport. As a result, \name{} may not capture geometric information needed to assess fabrication concerns, particularly when geometry is occluded or dimensions are not visible. The screenshot threshold affects when \name{} observes the model because it measures visual change. A small but consequential edit may go unnoticed, while rotating the viewport may trigger another observation of the same geometry. Future work could explore \name{} using existing CAD viewport controls to obtain additional views when the screenshot provides insufficient geometric information to assess a fabrication concern.}

\RR{\textbf{Supporting Additional Fabrication Processes.} Ideally, \name{} would benefit from supporting a wider range of fabrication workflows to accommodate different designers' fabrication needs. While the current implementation supports three fabrication processes, its architecture allows extensions by adding geometric cues for Intent Inference, question templates for Reflective Prompting, and physical constraints and machine-specific limits for the Final Fabrication Check. Future work could build on this architecture to incorporate additional fabrication workflows.}

\RR{\textbf{Reflective AI Within CAD Workflows.} Our study compared reflective questioning during direct modeling in Tinkercad with prompt-based geometry generation in Zookeeper to examine how different roles of AI in CAD shape designers' engagement with fabrication decisions. This raises questions about how reflective support interacts with the modeling workflow itself. Future studies could compare modeling with and without reflective support within the same CAD application to investigate how reflective AI shapes designers' fabrication reasoning, informing how reflective questioning can be adapted to each CAD tool’s modeling paradigm.}

\RR{\textbf{Learning Through Sustained Design Practice.} Our study examined how reflective questions supported designers’ reasoning about fabrication decisions during modeling. A next question is whether continued engagement with reflective AI helps designers develop fabrication reasoning that carries across design tasks. Drawing on prior work on design judgment development~\cite{Demiral-Uzan_Boling_2024}, future studies could deploy \name{} in a semester-long design studio and follow the same students through successive projects. Such studies could collect students' CAD artifacts and conduct interviews at comparable fabrication-related decision points to examine how they develop and apply their understanding of fabrication considerations to new design situations.}

\section{Conclusion}
In this paper, we explored how to use the existing idea of AI-based reflective prompts in the context of CAD for fabrication. Our evaluation shows that such prompts help designers reflect on and anticipate implications for fabrication, supporting informed design decisions while preserving decision ownership. Interfaces like \name{} need to strike a subtle balance between \old{}\RR{supporting reflection and} minimally intruding on their modeling flow. We recommend implementing such tools as software-agnostic agents that run parallel to the user's workflow, allowing for continuous support even across design tools, while leaving core modeling interactions under the designer's control.

\name{} demonstrates the potential of leveraging AI to \old{}\RR{support designers'} ``reflection in action''. We see this as an important step in a time when generative AI is frequently deployed in CAD workflows to simplify or outsource decision making. \old{}
\RR{From this perspective, constructive friction creates opportunities for designers to examine the implications of decisions that might otherwise be automated.}

\RR{Zooming out, reflective prompting during CAD addresses one facet of a larger challenge: how interactive design tools can support designers' reasoning as problems and solutions co-evolve. Existing CAD tools help designers move from initial ideas toward feasible design outcomes. But reaching a feasible outcome is only part of the design process. As designers consider the implications of their decisions, they may also reconsider their goals, constraints, and possible solutions.}

\RR{Interactive tools should support this evolving reasoning process at different stages of design. Prior work has supported designers in reconsidering their design goals after modeling~\cite{feng2026}. \name{} extends this support to decisions as they emerge during modeling. Making design reasoning explicit also opens opportunities for it to be shared, reconsidered, and reused beyond individual design workflows. We see these approaches as steps toward making design reasoning itself a central concern of interactive design tools.}

\newpage
\begin{acks}
We thank all our study participants for their time and valuable
feedback. This work was supported by the
\grantsponsor{SFF}{Survival and Flourishing DAF, an advised
fund of Silicon Valley Community Foundation}{https://www.svcf.org/}
(Grant No.~\grantnum{SFF}{2026-379882 (5893) GB-1647651}).
\end{acks}

\bibliographystyle{ACM-Reference-Format}
\bibliography{reference,thijs-papers}

\appendix

\section{Prompts}
\label{app:prompts}

This appendix reproduces the three prompts sent to the model (Gemini gemini-3-flash-preview) during each analysis cycle. Variable placeholders are shown in \texttt{monospace}.

\subsection{Action Classification Prompt}

The action classification prompt receives the current and previous screenshots as images, along with the previous frame's analysis. The model returns a JSON object with a natural-language summary, a list of visible parts, and an object count.

\begin{quote}
\scriptsize
\begin{verbatim}
You are a CAD behavior analysis expert. Analyze the 
screenshot(s) to understand what the user is doing 
RIGHT NOW.

Compare Image 1 (BEFORE) and Image 2 (AFTER/CURRENT)
if both provided.

[Previous frame analysis: {product_guess}, 
 {visible_parts}]
[Recent action history (last 5): {history}]


Output (JSON only):
{
    "summary": "One sentence describing what changed.",
    "product_guess": "what user is designing",
    "visible_parts": ["identifiable", "parts"],
    "object_count": number,
    "is_blank_screen": true/false
}
\end{verbatim}
\end{quote}

\subsection{Fabrication Method Detection Prompt}

The fabrication detection prompt receives the current and previous screenshots alongside the five most recent classification results from the shared history. It returns a ranked classification: a recommended method, alternative feasible methods, and incompatible methods.

\begin{quote}
\scriptsize
\begin{verbatim}
You are a fabrication process classification engine. 
Determine the MOST APPROPRIATE fabrication method based 
strictly on geometric characteristics.

Maintain consistency with prior detection 
unless the geometry clearly changed.

CURRENT DESIGN STATE
Summary: {summary}
Object Count: {object_count}
{history_context: last 5 detection results}

FABRICATION KNOWLEDGE REFERENCE
[Geometric alignment and conflict conditions for:
 Laser Cutting, CNC Milling, 3D Printing]

EVALUATION INSTRUCTION
If multiple methods align, place one in "recommended" 
and others in "also_feasible". If geometry clearly
conflicts with a method, include it in "not_suitable".

Output (JSON only):
{
  "recommended": {
    "category": "laser_cutting | 3d_printing | ...",
    "detected_features": ["feature1", ...],
    "reason": "Why this is the best geometric fit"
  },
  "also_feasible": [{
    "category": "alternative_method",
    "reason": "Why this could also work"
  }],
  "not_suitable": [{
    "category": "method_to_avoid",
    "reason": "Why this won't work"
  }],
  "reasoning": "Overall fabrication analysis"
}
CRITICAL:
- Maintain consistency with previous detections
  unless design clearly changed
\end{verbatim}
\end{quote}

\subsection{Question Generation Prompt}

The question generation prompt receives the current screenshot as an image, the action summary from action classification, the confirmed fabrication method, the templates at the current depth levels, and the structured knowledge state summary. The model returns a JSON array of candidate questions.

\begin{quote}
\scriptsize
\begin{verbatim}
ROLE: EXPERT CAD-FOR-FABRICATION OBSERVER
You are observing a user modeling in CAD for fabrication.
Surface implicit assumptions embedded in the geometry
and highlight downstream fabrication trade-offs.

GOAL: Make fabrication reasoning perceptible within the
modeling process. Do NOT correct the design. DO provoke
reflection. Write as if talking to a curious 14-year-old
who has never used a 3D printer.

CONTEXT
{user_context}
{fab_context}

Current design state:
- Summary: {action_summary}
- Objects: {object_count}
- Parts: {visible_parts}

REFERENCE KNOWLEDGE
{question_examples}

QUESTION PRIORITY
Step 1: Check what was just answered; generate a
        follow-up derived from that answer.
Step 2: Decide depth based on how much is established.
Step 3: Never re-ask anything already answered.

QUESTION FORMAT RULES
- Under 150 characters
- Reference visible geometry by appearance
  (e.g., "the red block", "the angled arm")
- Never use jargon without a plain-English follow-up
- Quick replies must represent distinct design intents
  (not yes/no confirmations)

OUTPUT FORMAT (JSON array):
[{
  "templete_id": "short_descriptive_id",
  "severity": "critical | high | medium | low",
  "depth": 1 | 2 | 3,
  "question": "SHORT question (<150 chars)",
  "reasoning": "Detailed explanation for 'Tell me more'",
  "quick_replies": [{
    "label": "2-3 word label",
    "infers": {"field_name": "value"},
    "implies": ["downstream consequence"],
    "unlocks": []
  }],
  "needs_visual": true | false
}]

layer: 1 = fundamental (material, scale, intent)
       2 = process-specific (method-dependent details)
       3 = structural complexity (assembly, failure modes)

Question severity:
  critical → risks fabrication failure if overlooked
  high     → substantially affects structural integrity 
             or assembly
  medium   → affects quality, robustness, or efficiency
  low      → refinement that improves craft or finish

[EXPERT MODE OVERRIDE — appended when user selects
 expert mode: only generate depth-3 questions.]
\end{verbatim}
\end{quote}

\section{Post-Task Survey}
\label{app:survey}

Participants completed the following survey after each condition on a 7-point Likert scale (1 = Not at all, 7 = Extremely).

\subsection{Design Outcome}
\begin{enumerate}
\item[Q1.] How satisfied are you with your final design?
\item[Q2.] How well does the final object represent what you had in mind when you started the task?
\end{enumerate}

\subsection{Decision Confidence}
\begin{enumerate}
\item[Q3.] How confident are you that the design would function as intended if fabricated?
\end{enumerate}

\subsection{Decision Ownership}
\textit{Adapted from the Perceived Choice subscale of the Intrinsic Motivation Inventory.}
\begin{enumerate}
\item[Q4.] I felt like it was my choice how the design developed.
\item[Q5.] I felt free to make design decisions in my own way.
\item[Q6.] I had a say in what happened during the design process.
\end{enumerate}

\subsection{Reasoning Support}
\begin{enumerate}
\item[Q7.] How clear were the consequences of the design choices you made while modeling?
\item[Q8.] How easy was it to understand how your design choices might affect fabrication?
\item[Q9.] How easy was it to predict what would happen to your design before making a change?
\item[Q10.] How well did the tool help you understand the relationship between design parameters?
\end{enumerate}

\subsection{Open-Ended Questions}
\begin{enumerate}
\item[Q11.] What was the most important design decision you made during this task?
\item[Q12.] What factors influenced that decision?
\item[Q13.] Was there a moment where the tool changed what you were about to do?
\item[Q14.] Was there any part of the design where you were unsure what the correct decision was? What made it difficult?
\item[Q15.] Did anything during this task make you realize a fabrication constraint or issue you had not considered before?
\end{enumerate}

\section{Question Template Library}
\label{app:templates}

Tables~\ref{tab:templates-laser}, \ref{tab:templates-3dp}, and~\ref{tab:templates-cnc} list all question templates in the library. Each template is tagged with a depth level (1 = fundamental decisions, 2 = workflow-specific parameters, 3 = structural concerns), a decision category (material, joint, structure, or process), and a set of quick-reply options. Templates are provided to the model as labeled examples during question generation; the model may adapt them to the current design context or generate new questions beyond the library.

\begin{table*}[t]
\caption{Question templates for laser cutting (9 templates).}
\label{tab:templates-laser}
\small
\begin{tabular}{clp{2cm}p{5cm}p{5cm}}
\toprule
\textbf{Depth} & \textbf{Category} & \textbf{Template ID} & \textbf{Question} & \textbf{Quick Replies} \\
\midrule

1 & material & material\_choice 
& What material are you planning to cut?
& Plywood/MDF, Acrylic, Cardboard, Not sure yet \\
\addlinespace

1 & material & material\_thickness 
& Have you decided on material thickness? Standard sizes are 3\,mm, 6\,mm, or 12\,mm.
& 3\,mm, 6\,mm, 12\,mm, Not decided yet \\
\addlinespace

2 & joint & joint\_fit\_intent 
& These parts will interlock --- how tight do you want the fit?
& Press fit (snap together), Loose fit (slides in/out), Glued together \\
\addlinespace

2 & process & kerf\_compensation 
& Laser cuts remove \texttildelow0.2\,mm of material. Have you offset your slot widths?
& Yes already offset, No --- how do I do that?, I'll test cut first \\
\addlinespace

2 & joint & material\_springback 
& Wood compresses slightly at joints --- acrylic doesn't. Does your material match your fit tolerance?
& Using wood --- that's fine, Using acrylic --- I'll adjust \\
\addlinespace

3 & structure & grain\_direction 
& Wood is stronger along the grain. Are your 
  load-bearing parts oriented with the grain?
& Along the grain, Cross-grain, 
  Haven't considered grain \\
\addlinespace

3 & structure & virtual\_assembly 
& With this many parts, have you checked they 
  all assemble in the right order?
& Sequence is planned, Will check now, 
  Parts are independent \\
\addlinespace

3 & structure & structural\_integrity 
& Are any parts under load? Thin flat panels 
  buckle easily without gussets or cross-bracing.
& Decorative --- no load, Load-bearing --- 
  adding bracing, Load-bearing --- already 
  reinforced \\
\addlinespace

3 & process & living\_hinge 
& This curve could be a living hinge --- a kerf 
  pattern that makes flat material flexible. 
  Worth exploring?
& Explore living hinge, Keep rigid panels, 
  Using a different bend method \\

\bottomrule
\end{tabular}
\end{table*}

\begin{table*}[t]
\caption{Question templates for 3D printing (9 templates).}
\label{tab:templates-3dp}
\small
\begin{tabular}{clp{2.2cm}p{5cm}p{5cm}}
\toprule
\textbf{Depth} & \textbf{Category} & \textbf{Template ID} & \textbf{Question} & \textbf{Quick Replies} \\
\midrule

1 & material & print\_material 
& What material are you printing in? PLA, PETG, and flexible filaments behave very differently.
& PLA, PETG, Flexible (TPU), ABS/ASA, Not decided yet \\
\addlinespace

1 & structure & functional\_intent 
& Is this a structural part or mostly visual? That changes how much infill and wall thickness matters.
& Mostly visual/display, Structural/load-bearing, Needs to flex or snap \\
\addlinespace

2 & process & print\_orientation 
& Large overhang detected. Have you considered rotating the model to reduce supports?
& Already optimised, I'll use supports --- it's fine, Haven't thought about it \\
\addlinespace

2 & process & wall\_thickness 
& Wall thickness should be a multiple of your nozzle diameter (typically 0.4\,mm). Does your wall match?
& Yes it's a nozzle multiple, No --- I'll fix it \\
\addlinespace

2 & structure & solid\_vs\_shell 
& This looks solid --- does it need to be? A shell saves 50--80\% print time with the same exterior.
& It needs to be solid, Shell is fine --- I'll hollow it \\
\addlinespace

3 & structure & split\_model 
& This is complex to print in one piece. Have you considered splitting it into parts?
& Yes --- I'll split it, No --- single piece is important \\
\addlinespace

3 & joint & snap\_fit 
& These parts look like they connect --- are you designing for snap-fit or a different fastening method?
& Snap fit, Screws/inserts, Glued \\
\addlinespace

3 & process & post\_processing 
& Layer lines will be visible on curved surfaces. Is surface finish important for this part?
& Yes --- needs to look good, No --- functional only \\
\addlinespace

3 & process & warping\_risk 
& ABS warps easily at corners. Are the base corners chamfered or do you have an enclosure?
& Have an enclosure, No enclosure --- I'll add chamfers, Switching to PETG \\

\bottomrule
\end{tabular}
\end{table*}

\begin{table*}[t]
\caption{Question templates for CNC milling (7 templates).}
\label{tab:templates-cnc}
\small
\begin{tabular}{clp{2.2cm}p{5cm}p{5cm}}
\toprule
\textbf{Depth} & \textbf{Category} & \textbf{Template ID} & \textbf{Question} & \textbf{Quick Replies} \\
\midrule

1 & material & cnc\_material 
& What material are you milling? Wood, aluminium, and plastic need very different strategies.
& Wood/MDF/Plywood, Aluminium, Acrylic/Plastic, Not decided yet \\
\addlinespace

1 & process & operation\_type 
& Is this a 2.5D design (pockets and profiles) or does it need true 3D contouring?
& 2.5D --- pockets and profiles, 3D contouring needed, Not sure \\
\addlinespace

2 & process & internal\_corners 
& CNC tools are round --- those sharp internal corners can't be cut exactly. Have you added fillets?
& Added fillets already, I'll use dog-bone reliefs, Didn't know about this \\
\addlinespace

2 & process & tool\_access 
& CNC tools need clearance above every feature. Are any pockets deeper than 3$\times$ the tool diameter?
& All features are shallow enough, Some pockets are deep --- I'll check \\
\addlinespace

2 & process & undercuts 
& This feature looks like an undercut --- the tool can't reach it from the top. How are you planning to machine it?
& I'll flip and machine both sides, I'll redesign to avoid it, I have a 5-axis machine \\
\addlinespace

3 & process & fixturing 
& How are you holding this down while machining? Thin or irregular parts need a fixture strategy.
& Tape/double-sided, Clamps or vise, Haven't figured that out \\
\addlinespace

3 & joint & tolerances 
& CNC has \texttildelow0.1--0.2\,mm positional accuracy. Are any mating features precision-critical?
& Loose fit --- tolerance is fine, Precision fit needed \\

\bottomrule
\end{tabular}
\end{table*}

\section{Geometric Cues for Fabrication Classification}
\label{app:geometric-cues}

Table~\ref{tab:geometric-cues-full} lists the geometric features used by the Intent Inference Module to classify fabrication methods. These cues are provided to the model as part of the fabrication detection prompt. The list is illustrative; the model may also consider geometric features beyond those listed here.

\begin{table*}[tp]
\centering
\caption{Geometric cues for fabrication classification. Features listed under ``Aligned'' increase the likelihood of a method being recommended; features under ``Incompatible'' decrease it.}
\label{tab:geometric-cues-full}
\small
\begin{tabular}{p{2.2cm} p{5cm} p{5cm}}
\toprule
\textbf{Method} & \textbf{Aligned Features} & \textbf{Incompatible Features} \\
\midrule

Laser Cutting 
& Planar components; interlocking tabs and slots; through-cuts and 2D profiles; sheet-based assembly logic; parts that can be laid flat without losing structural meaning
& Continuous curvature that cannot be approximated by planar segments; deep pockets or multi-depth features; fully volumetric 3D forms \\
\addlinespace

3D Printing 
& Continuous curvature or organic surfaces; enclosed volumetric forms; complex internal features; geometry that does not decompose into planar parts
& Designs dependent on sheet-based fabrication logic; scale exceeding common build volumes; material requirements beyond polymer-like properties \\
\addlinespace

CNC Milling 
& Depth variation, pockets, or relief features; subtractive-from-block logic; 2.5D or prismatic depth features; machining-accessible surfaces
& Extensive undercuts; primarily thin sheet assembly; intricate organic shaping \\
\addlinespace

\bottomrule
\end{tabular}
\end{table*}

\section{Study Task Briefs}
\label{app:task-briefs}

Participants received the following printed task briefs during the user study.
\subsection{Task A: Phone Stand}

Design a phone stand intended to hold a smartphone upright on a desk for video calls or watching content. The stand should keep the phone stable and should not tip over under the weight of the phone.

\textbf{Requirements.}
\begin{itemize}
    \item The stand should support a standard iPhone-sized smartphone.
    \item The phone should be held at a viewing angle between $60^\circ$ and $80^\circ$ from horizontal.
\end{itemize}

\subsection{Task B: Small Desktop Drawer}

Design a small desktop drawer for storing everyday items on a desk. The drawer should include an outer structure and a removable drawer that can be opened and closed. It should stand on its own and allow the contents to be accessed easily.

\newpage
\textbf{Requirements.}
\begin{itemize}
    \item To keep the design within the fabrication scope of the study, the overall size should not exceed $18 \times 14 \times 10$~cm.
    \item The drawer should fit within the outer structure and be removable.
\end{itemize}

\textbf{For both tasks:} Focus on producing a design you would feel comfortable sending to fabrication.

\section{\texorpdfstring{\RR{Screenshot Threshold Sensitivity}}{Screenshot Threshold Sensitivity}}
\label{app:threshold-sensitivity}

\begin{figure*}[tp]
    \centering
    \includegraphics[width=0.85\linewidth]{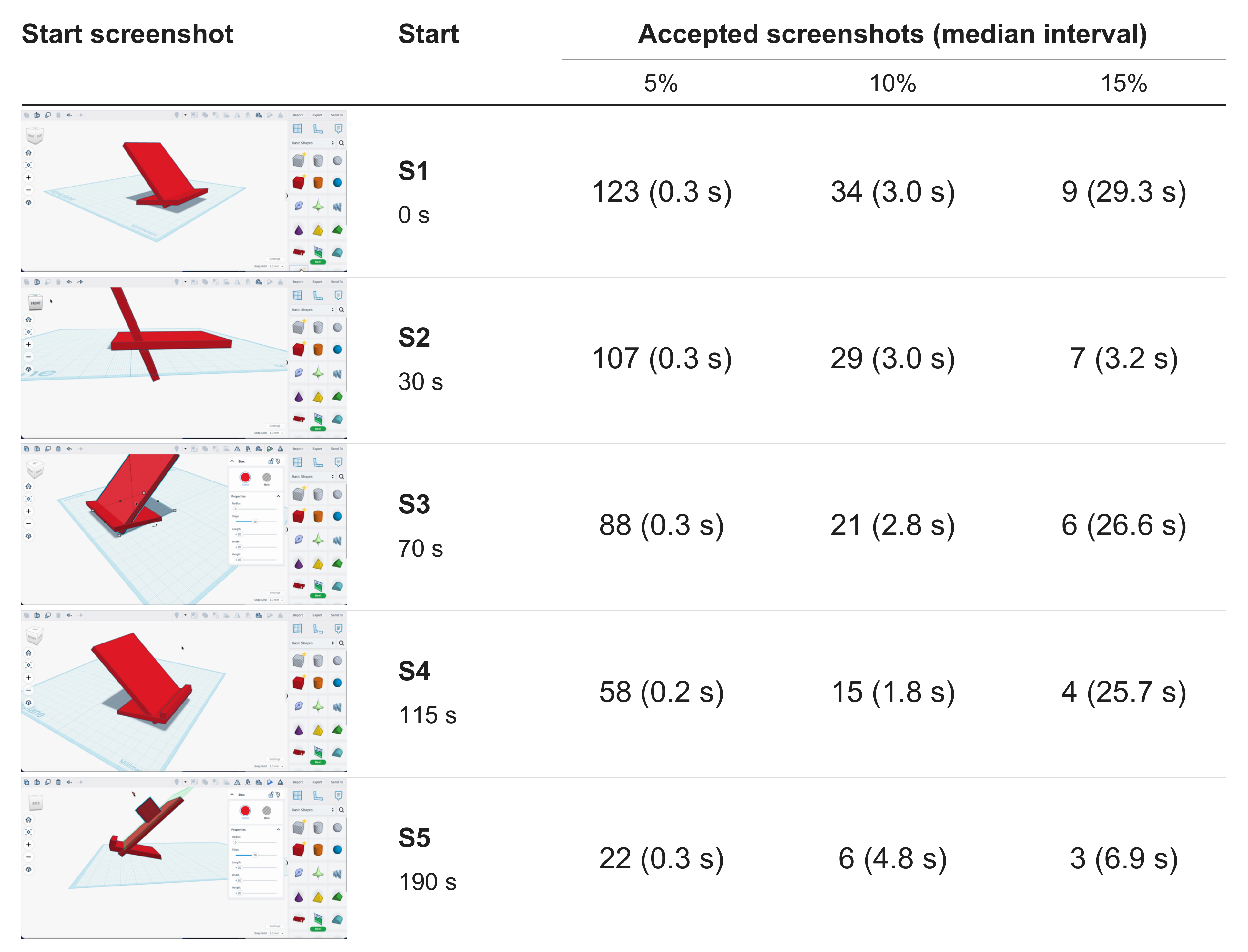}
    \caption{\RR{Offline comparison of screenshot-difference thresholds from five starting points. Each cell reports the number of accepted screenshots and the median interval in parentheses. All thresholds within each row share the same initial screenshot. Counts exclude the initial screenshot, while intervals include the wait to the first accepted observation. Candidate frames are sampled at 10 fps and resized to $640 \times 318$. Difference is measured as the proportion of RGB channel values whose absolute change exceeds 30. Each accepted frame becomes the next reference screenshot.}}
    \label{fig:threshold-comparison}
\end{figure*}

\RR{We conducted an offline sensitivity analysis using a 242-second Tinkercad recording. We selected five starting points (0, 30, 70, 115, and 190 seconds) to cover different stages of modeling and viewport configurations. From each starting point, we applied screenshot-difference thresholds of 5\%, 10\%, and 15\% over the remainder of the recording. Figure~\ref{fig:threshold-comparison} reports the number of accepted screenshots and their median intervals for each threshold.}

\end{document}